%% file: main.tex
\documentclass{fairmeta}

\usepackage{amsmath,amssymb}
\usepackage{wrapfig}
\usepackage[normalem]{ulem}

\AtBeginEnvironment{figure}{\setlength{\abovecaptionskip}{3pt}}
\AtBeginEnvironment{figure*}{\setlength{\abovecaptionskip}{3pt}}

\newcommand{\best}[1]{\uline{#1}}
\newcommand{\second}[1]{\dotuline{#1}}
\newcommand{\modelname}{DeFormer}
\newcommand{\cSDR}{cSDR}
\newcommand{\Kfull}{19}
\newcommand{\Kstems}{12}
\newcommand{\ciint}[2]{{\,\scriptsize$[#1,\,#2]$}}
\newcommand{\pmv}[1]{{\small\,$\pm #1$}}

\title{DeFormer: Latent-Based Music Source Separation Beyond Four Stems}

\author[1,2]{Or Tal}
\author[2]{Yossi Adi}

\affiliation[1]{FAIR at Meta}
\affiliation[2]{The Hebrew University of Jerusalem}
\abstract{
In music source separation, we aim to decompose a stereo music recording into a set of individual audio tracks, each isolating a specific instrument or group of instruments. Currently, most systems separate a given mixture considering a four-stem convention: drums, bass, vocals and a residual other that absorbs every other instrument.
In this work, we introduce \modelname{}, a music source separation model capable of separating a given mixture to \Kstems{} instrument group tracks (stems).
Expanding the task from $4$ to \Kstems{} demands greater sensitivity to instrument-specific cues due to finer distinctions in the target distribution, e.g., sparsity, spectral (or timbral) entanglement, etc.
\modelname{} addresses these challenges by combining an architecture that extends cross-source interaction during separation with a training recipe adapted to sparse and skewed supervision.
On our held-out set, \modelname{} reaches $6.59$ dB mean \cSDR{} over \Kstems{} targets, $1.06$ dB ahead of the closest of four baselines we retrain at the same target count.
\modelname{} also demonstrates a notable gap in subjective performance on both general audio quality and adjacent source bleeding, measured in a conducted human study involving domain-expert annotators with professional music production backgrounds.
}

\date{December 16, 2026}
\correspondence{Or Tal at \email{ortal1@meta.com}}
\metadata[Code and Model Checkpoints]{\url{https://github.com/facebookresearch/DeFormer}}
\metadata[Project page and examples]{\url{https://facebookresearch.github.io/DeFormer/}}

\begin{document}

\maketitle

\input{sections/introduction}
\input{sections/related_work}
\input{sections/data}
\input{sections/method}
\input{sections/results}
\input{sections/conclusion}

\clearpage
\input{sections/statements}

\clearpage
\bibliographystyle{plainnat}
\bibliography{refs}

\clearpage
\beginappendix
\input{sections/appendix}

\end{document}

%% file: sections/introduction.tex
\vspace{-0.1cm}
\section{Introduction}
\label{sec:intro}
Modern music is commonly produced in layers, where a recording is built from separate tracks of grouped instruments (stems), balanced and summed into the single stereo mixture.
Music source separation aims to retrieve the decomposition by recovering the stems from the mixture \citep{drnn-singingvoice}.
Such separation enables applications in music information retrieval \citep{gomez2018jazz}, transcription \citep{manilow2020simultaneous}, music education \citep{cano2014pitch} and generative modeling \citep{tal2024joint,parker2024stemgen}.
Nowadays, music source separation systems are mostly built and evaluated against the traditional four-stem taxonomy: bass, drums, vocals and everything else grouped under ``other'' \citep{demucs-ht,bs-roformer,scnet,sdx23-music}.

This partition reflects the structure of the data rather than the intended taxonomy. Clean, aligned, per-instrument multi-tracks are difficult to source and rarely public.
MoisesDB~\citep{moisesdb}, one of the largest datasets in the field supporting a target taxonomy beyond the standard $4$-stem setting, contains $240$ tracks. While valuable for model evaluation, its limited scale makes it insufficient for training state-of-the-art models.
The $4$-stem partition is also a simpler one from acoustic perspective, as vocals, drums and bass occupy distinct spectral and temporal characteristics, while a real mix's guitars, keys and woodwinds collapse into \emph{other}, a placeholder rather than a source.

To explore task expansion at a larger data scale, we annotated $\sim15$k stemmed songs, which revealed three difficulties that become more acute beyond four stems (Sec.~\ref{sec:data}).
(i) \emph{The targets are entangled.} Unlike the four-stem classes, finer families share spectral and timbral properties, so a stem's content is often absorbed by a timbrally similar slot, leaving its own slot silent; e.g. \emph{sound-effect} risers routed to \emph{drums}.
(ii) \emph{The labels are uncertain, and not exclusive.} Naming an isolated stem's family is subjective, not measurement: three independent expert annotators returned identical labels on only 56.4\% of stems, and some tracks carry two families at once, e.g. sitar and percussion.
(iii) \emph{Supervision is sparse and skewed.} Three stems appear in $\geq70\%$ of songs, while all others appear only in $40\%$ or under, with the rarest stem in $<3\%$; so some slots could collapse to silence prediction.

In this work we introduce \modelname{}, a music source separation model that separates a given music mixture into \Kstems{} stems. Entanglement drives the design. Existing separators can relate targets only implicitly, through layers shared before the targets diverge at the output (Sec.~\ref{sec:related}); \modelname{} makes this interaction explicit. A linear map expands the encoded mixture into \Kstems{} streams at the bottleneck, which attend to one another along time and frequency. Separating at the bottleneck allows for cross-source joint attention interaction, prior to parallel decoding of each stream back to waveform using a shared decoder module and an affine per-stem output layer.
In our proposed training scheme, every mixture is constructed around a uniformly sampled anchor, multi-label stems are scored against the sum of their corresponding output slots, and the objective penalizes leakage into absent slots. For the primary $12$-stem comparison, we retrain all baselines on the same corpus and training budget.
\modelname{} outperforms all four baselines retrained for \Kstems{} targets, improving mean \cSDR{} over the best-performing baseline by 1.06 dB on our held-out set and by 0.58 dB on MoisesDB (Sec.~\ref{sec:results:objective}).

A blind listening study with $80$ domain experts with professional music-production experience further shows that \modelname{} achieves the highest mean ratings among the evaluated systems for both audio quality and source isolation. In a sequential ablation with the objective held fixed, our proposed Fusion and De-Mix components improve mean \cSDR{} by $1.30$ dB over the $348M$-parameter scaled SCNet baseline while using fewer than half as many parameters (Sec.~\ref{sec:results:ablations}).\\
Our main contributions are:
\setlength{\leftmargini}{1.2em}
\begin{itemize}\setlength{\itemsep}{0pt}\setlength{\parskip}{0pt}
\item Analysis of what makes \Kstems{}-source separation hard, namely spectrally overlapping targets under sparse, skewed supervision (Sec.~\ref{sec:data}), together with a failure analysis showing that the weakest stems collapse to silence and that their content gets routed to timbrally similar stems, and a controlled experiment showing that equal data per stem does not change which stems are easy to separate (Sec.~\ref{sec:results:objective});
\item \modelname{}, which extends cross-source interaction in the separation process: stem streams attend to one another at the bottleneck latent (De-Mix) and to the mixture through the skip connections (Fusion). \modelname{} outperforms all retrained baselines in both objective evaluation and a subjective study with $80$ music professionals (Sec.~\ref{sec:results});
\item A reproducible \Kstems{}-stem evaluation on public data: we release our models together with a MoisesDB segment list, its mapping to our taxonomy and our scoring script, and document the taxonomy, which maps $98$ instrument labels onto \Kstems{} stems with no residual \emph{other} stem (App.~\ref{app:taxonomy}).
\end{itemize}

%% file: sections/related_work.tex
\section{Related work}
\label{sec:related}

Four stems became the standard target set for reasons of data and convention rather than of method.
The convention was not there at the start: music source separation began as unsupervised spectrogram factorization, splitting a magnitude spectrogram into non-negative spectral components and activations with no notion of a named instrument \citep{nmf-monaural}.
Supervised deep models replaced the factorization with a learned time-frequency mask, first for singing-voice extraction \citep{drnn-singingvoice}.
Feed-forward and recurrent variants followed, whose gains came as much from augmentation and blending as from architecture \citep{uhlich-blending}.
Two things then fixed the shape of the field.
MUSDB18 supplied a common corpus of full tracks with four stems: vocals, drums, bass, and everything else lumped into \emph{other} \citep{musdb18,musdb18hq}.
The separation evaluation campaigns then turned SDR into the reporting convention \citep{museval-sisec2018,sdx23-music}.

Architecturally the work split into two lineages that merged only recently.
Waveform-domain models discarded the spectrogram, from a one-dimensional U-Net over raw samples \citep{wave-u-net} through masking in a learned basis \citep{conv-tasnet} to Demucs \citep{demucs-waveform}.
Spectrogram-domain models kept the STFT and pushed on the network instead, from recurrent baselines \citep{open-unmix} and widely used pre-trained four-stem models \citep{spleeter} to dense blocks and U-Nets that factorise time-frequency structure explicitly \citep{takahashi2020d3net,tfc-tdf-unet}.
The two lineages then converged: KUIELab-MDX-Net blends a time-frequency branch with a time-domain one \citep{mdxnet-kuielab}, Hybrid Demucs runs both branches in parallel and sums them inside the network \citep{demucs-hybrid}, and HTDemucs replaces the innermost layers of each with a cross-domain transformer \citep{demucs-ht}.

More recently the spectrogram side has led again.
It splits the spectrum into subbands and models them with recurrent \citep{bsrnn} or rotary-attention \citep{bs-roformer,wang2023mel} networks, or compresses the bands at unequal rates through a convolutional encoder--decoder \citep{scnet}.
This family reports the strongest four-stem results published on MUSDB18-HQ, and these are the systems we compare against.

In these subband models, targets do not interact explicitly during separation: they diverge at the output, as channel groups of a shared decoder or as per-target mask heads.
Separation beyond four stems has been studied within single instrument families, e.g. drums (\citealp{stemgmd-larsnet}; \citealp{idm-drums}), choirs (\citealp{choir-satb}; \citealp{unsup-ddsp-choir}) and orchestras (\citealp{synthsod}; \citealp{spheres-orchestral}); these settings fix a small, homogeneous target set and often rely on side information such as F0 or a score.

Work on heterogeneous mixtures keeps the targets even more distinct, requesting one stem at a time through a query \citep{query-zeroshot,banquet-beyond4stems}, from one network that returns one requested target at a time (\citealp{lee2019audio}) to a single stem-agnostic bandsplit decoder conditioned on an audio-query embedding (Banquet).
That choice makes the stem count a property of inference rather than of the model, and leaves nothing tying the requested stems to each other.

Explicit source coupling exists elsewhere: X-UMX (\citealp{xumx}) bridges per-source networks, generative models couple stems through a joint prior (\citealp{msdm}) or iterative conditioning (\citealp{dependency-nade}), and speech separators let speaker streams interact (\citealp{sepreformer}; \citealp{septda}).
Joint attention with per-stream weights (\citealp{mmdit}) and aligned positions across streams (\citealp{mmaudio}) come from multimodal generation.
We depart from these: all targets are emitted in one pass from a decoder shared across slots, after per-target streams with their own weights interact within a shared latent representation, not by repeated conditioned inference.

%% file: sections/data.tex
\section{Data}
\label{sec:data}
\begin{wrapfigure}[17]{r}{0.44\textwidth}
\vspace{-2.2cm}
\centering
\includegraphics[width=0.44\textwidth]{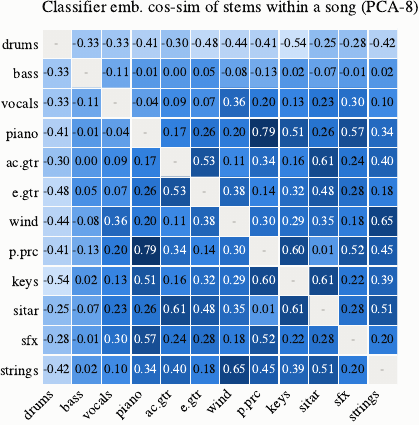}
\vspace{-18pt}
\caption{\textbf{Most targets are similar.}
Mean pairwise cos-sim measured in $8$ dim. PCA projected classifier embedding.
Across the tested PCA dimensionalities, drums and bass remain the most isolated.}
\label{fig:similarity}
\end{wrapfigure}

Large-scale datasets for stem separation remain scarce. MoisesDB~\citep{moisesdb}, comprising $240$ songs, enables $12$-way evaluation but is insufficient for large-scale training.
Hence, we annotate an internal set of $\sim15$k songs to expand the task from $4$ to $12$ stems (App.\ref{app:taxonomy}). We split the data by artist into $13{,}741$ / $783$ / $765$ songs for training, validation and evaluation (App.~\ref{app:corpus}). In the following we examine the challenges arising from this expansion, which motivate our design choices.

\paragraph{The targets are spectrally entangled.}
The standard bass, drums, vocals, and \emph{other} partition is not merely driven by data availability; these targets exhibit less spectral and timbral overlap. Fig.~\ref{fig:similarity} shows cosine similarities between pre-prediction-head embeddings of a single-stem classifier trained on our data. The standard $4$ stems are the most distinct, whereas every additional stem has at least one counterpart with similarity $\geq0.45$.
This entanglement, also reflected in the difficulty experienced by professional music producers in distinguishing stems, motivates our spectral design (SD/SU, frequency attention, FIS-RoPE; Sec.~\ref{sec:method:arch}).

\paragraph{Labels are uncertain and multi-valued.}
Three professional music producers independently annotated each stem (App.~\ref{app:annotation}). Full $3/3$ consensus occurred in only 56.4\% of cases, further highlighting the ambiguity between stems. Relaxing consensus to $2/3$ retains 94.0\% of examples instead of discarding 43.6\% of the data. Moreover, stems may contain multiple sources (e.g., sitar and percussion). We therefore retain labels agreed upon by at least two annotators, $\mathcal{Y}=\cup_{i\neq j}{A_i\cap A_j}$, where $A_j$ denotes annotator $j$'s labels, naturally supporting multi-label targets.

\begin{figure}[t]
\centering
\includegraphics[width=0.99\textwidth]{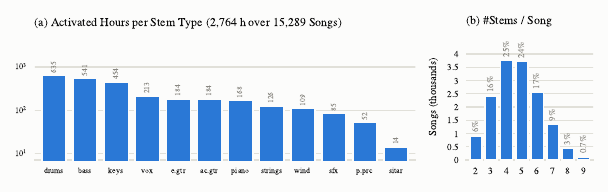}
\caption{
Skewed distribution of audio hours differing by order of magnitude; most songs have $<6$ stems.
\textbf{(a)} Total \emph{activated} hours of the \Kstems{} stem types.
\textbf{(b)} Stems per song; none contributes $\geq10$.}
\label{fig:corpus_stats}
\end{figure}
\paragraph{Supervision is sparse and skewed.} As expected, most songs contain bass and drums while the presence of pitched percussion or woodwinds is notably lower; Fig.~\ref{fig:corpus_stats}a shows the distribution of activated (non-silent) audio hours in our corpus.
In addition, as seen in Fig.~\ref{fig:corpus_stats}b, $49\%$ of the songs in our corpus only have $4$ or $5$ stems in their mix, with less than $4\%$ having $8$ or more, so mixtures that include multiple stems are themselves rare, and the stems that do appear together fall into a few recurring combinations (App.~\ref{app:cooccurrence}).

Training mixtures are formed by summing stems. In an attempt to address sparsity of the data, we build each training example around a sampled anchor stem type, drawn uniformly over the \Kstems{} types so that rare stems anchor as often as common ones.
A $4$\,s window is then drawn uniformly within the anchor's \emph{activated} (non-silent) regions.
To create the \emph{mix} input we sum all other stems of that song that are \emph{active} in the sampled window, so the number of stems present in the \emph{mix} follows the recording.
In addition, with probability $p_{\mathrm{mix}} = 10\%$ we additionally fill slots the song leaves empty by randomly sampling \emph{active} segments from other songs in our corpus (App.~\ref{app:config}).

%% file: sections/method.tex
\section{Method}
\label{sec:method}

\subsection{Problem setup}
\label{sec:method:problem}

Let $\omega \in \mathbb{R}^{f_s d \times c}$ denote an audio signal of duration $d$ seconds, sampled at rate $f_s$ with $c$ channels.
A mixture is the sum of $K$ stems, and the task is to invert that sum: given only $\omega$, the model $f_\theta$ aims to recover estimates as close as possible to the sources that produced it,

\noindent
\begin{minipage}{0.5\textwidth}
\begin{equation}
\omega \;=\; \textstyle\sum_{i \in \{1, \dots, K\}} \omega_{s_i},
\label{eq:mixture}
\end{equation}
\end{minipage}%
\begin{minipage}{0.5\textwidth}
\begin{equation}
f_\theta: \omega \;\longmapsto\; (\hat{\omega}_{s_1}, \dots, \hat{\omega}_{s_K}),
\label{eq:task}
\end{equation}
\end{minipage}

\noindent
with $\omega,\, \omega_{s_i},\, \hat{\omega}_{s_i} \in \mathbb{R}^{f_s d \times c}$, each stem a waveform holding one or more instrument recordings that jointly compose the song.

The model separates at the \emph{latent} level, a design choice that lets per-stem streams interact before decoding (Sec.~\ref{sec:method:arch}): it emits one $z_{s_i}$ per slot and returns each to the waveform domain as $\hat{\omega}_{s_i} = \mathrm{Dec}_i(z_{s_i})$, where $\mathrm{Dec}_i = \mathrm{SU}_i \circ S$ composes a trunk $S$ shared by every slot with a single affine output layer $\mathrm{SU}_i$ of its own.
We add an \emph{approximate additivity} secondary objective: decoding the sum of stem latents should return the mix, $\lVert \frac{1}{K}\sum_i \mathrm{Dec}_i( \sum_{j \in \{1, \dots, K\}} z_{s_j} ) - \omega \rVert_1 \rightarrow 0$.

\begin{figure}[t]
\centering
\includegraphics[trim=19.8 10.4 20.5 8.8, clip, width=0.99\textwidth]{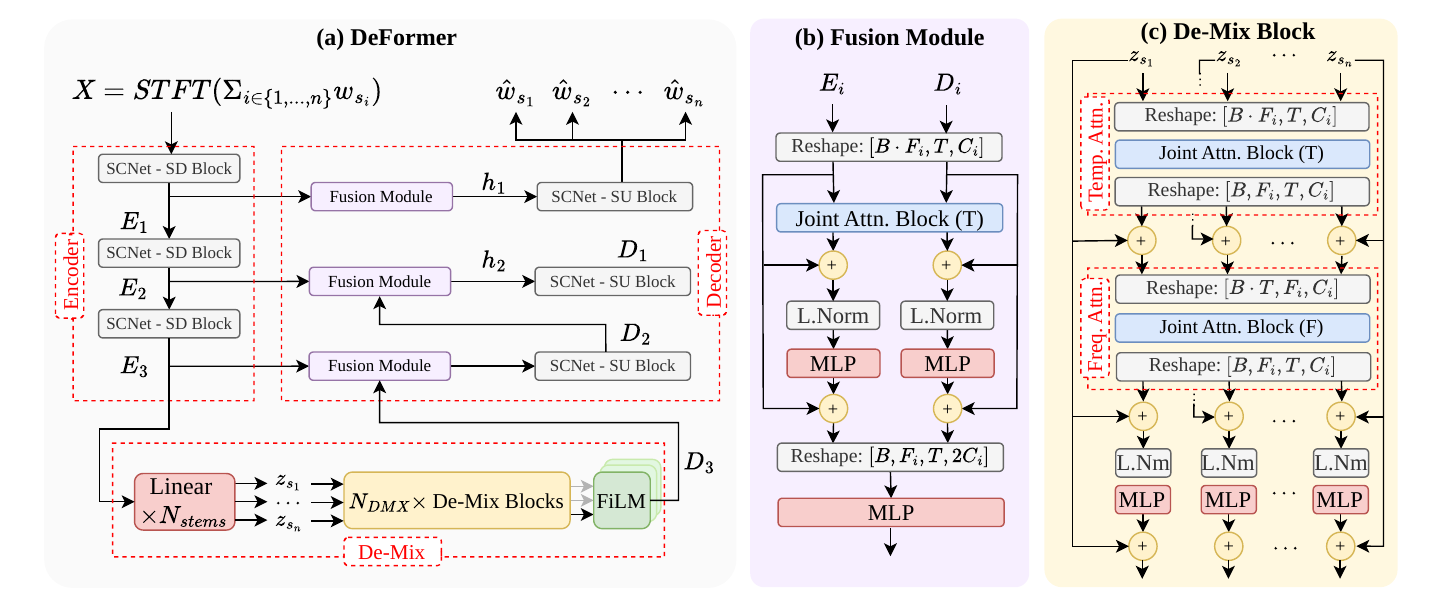}
\caption{\textbf{\modelname{}.}
\textbf{(a)} Overview of the proposed model. Per-stem streams are formed at the bottleneck and interact in the De-Mix module. The decoder is shared across slots but for a single affine output layer, and each stem latent is decoded independently.
\textbf{(b)} Fusion module architecture.
\textbf{(c)} A De-Mix block attends over $m=K$ slot streams, once along time and once along frequency.}
\label{fig:arch}
\end{figure}

\subsection{Architecture}
\label{sec:method:arch}
\modelname{} (Fig.~\ref{fig:arch}a) encodes an input mixture spectrogram using sparse down-sampling (SD) blocks, expands it into $K$ latent streams in a \emph{De-Mix} module, and walks back up, joining each encoder skip to its decoder stream in a \emph{Fusion} module and passing its output via sparse up-sampling (SU) blocks and an inverse STFT to return the waveforms at the top, see blocks description in App.~\ref{app:arch:sdsu}.

\begin{wrapfigure}[26]{r}{0.43\textwidth}
	\vspace{-0.4cm}
    \centering
    \includegraphics[
        trim=19.8 24.6 21.5 24.3,
        clip,
        width=\linewidth
    ]{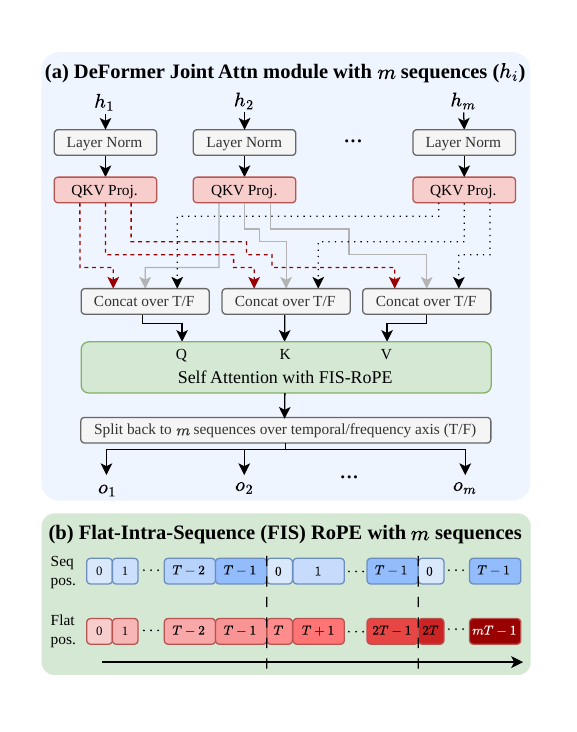}
    \vspace{-0.7cm}
    \caption{
        \textbf{(a)} Joint attention over $m$ seq., attending to one another
        while keeping their own Norm and projections.
        \textbf{(b)} FIS-RoPE positions: per-seq. and flat along a token axis.
    }
    \label{fig:jab}
\end{wrapfigure}
Our design targets the entanglement of Sec.~\ref{sec:data}: separation happens at the bottleneck latent, where per-stem streams can attend to one another before decoding. Building on SCNet, we keep its SD and SU blocks unchanged and replace its fusion and separation modules with our \emph{Fusion} and \emph{De-Mix} modules, both built around joint attention blocks. All slots share one decoder except for a final per-slot affine layer, which gives each slot its own gain for a finer per-stem reconstruction, following SCNet, at $0.17\%$ of the model parameters.
Each joint attention module (Fig.~\ref{fig:jab}a) attends $m$ sequences ($h_i$) at once while keeping them distinct, and output $m$ sequences ($o_i$).
Attention is the only shared operation, so the sequences are distinguished only by their own weights and positions.
We extend RoPE \citep{su2024roformer} to carry two positions (Fig.~\ref{fig:jab}b): (i) flat along the token axis, and (ii) per sequence positions, resetting at each boundary, resulting in an aligned relative position encoding in a cross-source manner.

In De-Mix (Fig.~\ref{fig:arch}c), a linear map expands the deepest encoder output into $K$ streams, one per stem. The streams then interact through cross-source attention: each block attends jointly over all $K$ streams, once along time and once along frequency, while every stream keeps its own projections and feed-forward weights.
In Fusion (Fig.~\ref{fig:arch}b), each decoder stream and the adjacent encoder skip attend jointly over time alone with frequency folded into the batch, replacing SCNet's convolutional fusion.
As skips are shared by every slot, attention is where a stream draws the details relevant to it; streams interact with one another only in De-Mix.

\subsection{Training objective}
\label{sec:method:loss}
With architecture focused on improving spectral modeling, and \cSDR{} being the main objective evaluation metric - we focus our main optimization goal on reconstruction, emphasizing spectral losses, and add regularization terms to discourage bleeding and silence prediction in rare stem bins.

\subsubsection{Reconstruction terms}
\label{sec:method:loss:reconstruction}
We denote the present stem slots that combine the mix as $\mathcal{P} \subseteq \{1, \dots, K\}$, and the paired set over present stems as $\mathcal{X}(\mathcal{P})=\{(\hat{\omega}_i,\omega_i)\}_{i\in\mathcal{P}}$.
Similarly, we denote $\mathcal{A}$ for the complement of $\mathcal{P}$.
We let $\alpha_L^{i}$ be a scale hyperparameter that varies per loss $L$ and stem $i$.
The first of two reconstruction terms is the mean absolute error in the waveform domain; and the second supervises the spectral envelope, comparing power mel spectrograms at the single resolution $n_0 = 1024$ over $F = 64$ bands, with $P_n(u)$ the mel power spectrogram of $u$:
\begin{equation}
    \ell_1\big(\mathcal{X}(\mathcal{P})\big)=
        \textstyle\sum\limits_{i,(\hat{u},u)\in\mathcal{X}(\mathcal{P})}\frac{\alpha_{\ell_1}^i}{\lvert \mathcal{P} \rvert}\lVert \hat{u}- u \rVert_{1} ; \quad \ell_\text{mel}\big(\mathcal{X}(\mathcal{P})\big)=
        \textstyle\sum\limits_{i,(\hat{u},u)\in\mathcal{X}(\mathcal{P})}\frac{\alpha_\text{mel}^i}{\lvert \mathcal{P} \rvert}\big\lVert P_{n_0}(\hat{u}) - P_{n_0}(u) \big\rVert_1,
\label{eq:l1mel}
\end{equation}

\noindent where $\lVert \cdot \rVert_1$ is the mean absolute value over all axes and $(\hat{u}, u)$ is any estimate--reference pair.
To further emphasize the spectral component we adopt the multi-resolution spectral loss~\citep{encodec} and swap the mel spectrograms with complex STFTs; taken over window lengths $\mathcal{N} = \{512, 1024, 2048\}$, writing $\Delta_n = X_n(\hat{u}) - X_n(u)$ for the difference of the complex STFTs and $\Delta^{\mathrm{re}}, \Delta^{\mathrm{im}}$ for its real and imaginary parts,
\begin{equation}
\ell_{\mathrm{cstft}}\bigl(\mathcal{X}(\mathcal{P})\bigr)
=
\frac{1}{\lvert\mathcal{P}\rvert}
\sum\limits_{i,(\hat{u},u)\in\mathcal{X}(\mathcal{P})}
\Biggl[
\frac{\alpha_{\mathrm{cstft}}^i}{\lvert\mathcal{N}\rvert}
\sum\limits_{n\in\mathcal{N}}
\sqrt{
\frac{1}{C F_n T_n}
\sum\limits_{c,f,t}
\left(
(\Delta^{\mathrm{re}}_{n,cft})^2
+
(\Delta^{\mathrm{im}}_{n,cft})^2
\right)}
\Biggr].
\label{eq:cstft}
\end{equation}
The full reconstruction term is

\begin{equation}
\mathcal{L}_\text{recon}=\ell_1\big(\mathcal{X}(\mathcal{P})\big) + \ell_\text{mel}\big(\mathcal{X}(\mathcal{P'})\big) + \ell_\text{cstft}\big(\mathcal{X}(\mathcal{P'})\big) ; \mathcal{P'}\subseteq \mathcal{P}.
\label{eq:reconstruction}
\end{equation}

where $\mathcal{P'}$ is a subset of the present stems.
To further discourage zero prediction for the less frequent stems, we increase their relative weight $\alpha_L^i$ in the loss components.
The spectral terms dictate most of the memory use, so $\ell_{\text{mel}}$ and $\ell_{\text{cstft}}$ are only computed on a uniformly sampled subset of the present slots (App.~\ref{app:config}).

\subsubsection{Additional terms}
\label{sec:method:loss:additional}
Due to the sparsity and skewness of our stem distribution, and considering our main train objective, the less frequent stems are more prone to \emph{residual dump (bleeding)} or \emph{silence prediction}.
We add three regularization terms.

First, we include a \emph{remix consistency} term to discourage zero prediction.
Assuming that a rare stem, e.g. sitar, converged to predicting silence; then, including a consistency term for the remix over present stems gives these rare slots another presence in the loss while excluding them when they are absent, penalizing zero prediction.
Specifically, we denote the remix $\hat{\omega} = \sum_{i \in \mathcal{P}} \hat{\omega}_{s_i}$, and include the remix consistency term (using $\alpha_{L}^\text{remix}$ for each loss $L$):
\begin{equation}
\mathcal{L}_{\mathrm{remix}} =\ell_1(\{(\hat{\omega}, \omega)\}) + \ell_\text{mel}(\{(\hat{\omega}, \omega)\}) + \ell_\text{cstft}(\{(\hat{\omega}, \omega)\})
\label{eq:remix}
\end{equation}

Second, to decrease leakage of residual error into less frequent stems (bleeding), we add another regularization over the absent terms.
As an absent slot has no reference, only energy it should not emit, we regularize it with a leakage ratio in the mel domain,
\begin{equation}
\mathcal{L}_{\mathrm{absent}} \;=\;
\frac{\alpha_\text{absent}}{\lvert \mathcal{A} \rvert} \sum_{j \in \mathcal{A}}
\frac{\lVert P_{n_0}(\hat{\omega}_{s_j}) \rVert_1}
     {\lVert P_{n_0}(\omega) \rVert_1} ,
\label{eq:absent}
\end{equation}
which equals one when the slot emits the energy of the whole mixture and vanishes as it goes silent.

Last, to support our secondary objective to yield an approximately additive latent representation (Sec.~\ref{sec:method:problem}), we include an additivity term where we define $\hat{\omega}_\Sigma=\frac{1}{\lvert \mathcal{P} \rvert}\sum_{i\in\mathcal{P}}\text{Dec}_i(\sum_{j\in\mathcal{P}}z_{s_j})$, and denote the additivity term (using $\alpha_{L}^\text{add}$ for each loss $L$)
\begin{equation}
\mathcal{L}_{\text{add}} = \ell_1(\{(\hat{\omega}_\Sigma, \omega)\}) + \ell_\text{mel}(\{(\hat{\omega}_\Sigma, \omega)\}) + \ell_\text{cstft}(\{(\hat{\omega}_\Sigma, \omega)\}).
\label{eq:additivity}
\end{equation}

\begin{table*}[!t]
\caption{\textbf{Separation over \Kstems{} slots} measuring \cSDR{} (dB), over \emph{re-trained} baselines.
Every score is a median over the items of the evaluation set, with \emph{All} the mean over the slots that set can score, and \emph{no-VDB} the same mean excluding bass, drums and vocals.
Per-stem intervals in Table~\ref{tab:ci} (App.~\ref{app:ci}).}
\label{tab:full12}
\centering
\footnotesize \setlength{\tabcolsep}{2.0pt}
\resizebox{\textwidth}{!}{%
\begin{tabular}{lc*{14}{c}}
\toprule
Method & Data & All & no-VDB & Bass & Drum & Vocl & Keys & SFX & EGtr & Pian & AGtr & Strg & Wind & PPrc & Sitr\\
\midrule
Banquet   & \multirow{6}{*}{\rotatebox[origin=c]{90}{MoisesDB}} & $2.95$\ciint{2.68}{3.39} & $0.60$ & $11.17$ & $9.84$ & $6.64$ & $0.28$ & $0.00$ & $1.28$ & $0.90$ & $1.35$ & $0.37$ & $0.64$ & $0.00$ & -- \\
HTDemucs  &                          & $2.10$\ciint{1.98}{2.26} & $0.19$ & $8.88$ & $7.91$ & $4.76$ & $0.30$ & $0.00$ & $0.43$ & $0.17$ & $0.57$ & $0.02$ & $0.02$ & $0.01$ & -- \\
SCNet~L  &                          & $3.62$\ciint{3.19}{4.26} & $1.03$ & $12.20$ & $11.35$ & $8.07$ & $0.66$ & $0.13$ & $1.83$ & $1.39$ & $2.14$ & $0.95$ & $1.09$ & $0.02$ & -- \\
BS-RoFormer  &                          & $3.82$\ciint{3.34}{4.86} & $1.52$ & $11.35$ & $10.47$ & $8.04$ & \best{$1.39$} & $0.12$ & $2.75$ & $1.95$ & $2.28$ & $1.00$ & \second{$2.64$} & $0.01$ & -- \\
\modelname{}      &                          & \second{$4.40$}\ciint{3.83}{5.52} & \second{$1.74$} & \second{$13.41$} & \second{$11.92$} & \second{$9.15$} & \second{$0.99$} & \best{$0.33$} & \second{$2.89$} & \best{$2.42$} & \second{$3.38$} & \second{$1.37$} & $2.46$ & \second{$0.08$} & -- \\
\modelname{} ($+$ adv FT) &                          & \best{$4.61$}\ciint{4.02}{5.79} & \best{$1.97$} & \best{$13.69$} & \best{$12.13$} & \best{$9.19$} & $0.90$ & \second{$0.20$} & \best{$3.47$} & \second{$2.39$} & \best{$3.91$} & \best{$1.44$} & \best{$3.29$} & \best{$0.14$} & -- \\
\midrule
Banquet   & \multirow{6}{*}{\rotatebox[origin=c]{90}{Internal}} & $4.55$\ciint{4.17}{4.99} & $2.44$ & $12.72$ & $12.20$ & $7.69$ & $2.93$ & $0.24$ & $3.72$ & $3.21$ & $4.65$ & $2.35$ & $3.46$ & \best{$0.29$} & $1.15$ \\
HTDemucs  &                           & $2.36$\ciint{2.10}{2.61} & $0.48$ & $9.66$ & $9.50$ & $4.87$ & $1.16$ & $0.00$ & $0.33$ & $0.36$ & $1.82$ & $0.09$ & $0.57$ & $0.00$ & $0.00$ \\
SCNet~L  &                           & $5.26$\ciint{4.81}{5.76} & $2.90$ & $14.40$ & $13.85$ & $8.83$ & $3.62$ & $0.19$ & $4.66$ & $3.62$ & $5.91$ & $2.61$ & $4.09$ & $0.03$ & $1.33$ \\

BS-RoFormer  &                           & $5.53$\ciint{5.11}{6.02} & $3.38$ & $13.37$ & $13.15$ & $9.34$ & $3.57$ & $0.37$ & $4.98$ & $4.27$ & $5.89$ & $3.47$ & $5.27$ & $0.23$ & $2.40$ \\
\modelname{}      &                           & \second{$6.59$}\ciint{6.01}{7.25} & \second{$4.12$} & \second{$16.12$} & \second{$15.47$} & \second{$10.37$} & \best{$4.76$} & \second{$0.42$} & \second{$6.14$} & \second{$5.56$} & \second{$7.37$} & \second{$3.99$} & \second{$5.59$} & $0.10$ & \second{$3.17$} \\
\modelname{} ($+$ adv FT) &                           & \best{$6.98$}\ciint{6.35}{7.69} & \best{$4.61$} & \best{$16.39$} & \best{$15.50$} & \best{$10.39$} & \second{$4.65$} & \best{$0.44$} & \best{$7.96$} & \best{$5.96$} & \best{$7.71$} & \best{$4.30$} & \best{$6.38$} & \second{$0.26$} & \best{$3.80$} \\
\bottomrule
\end{tabular}%
}
\end{table*}
\subsubsection{Overall objective and refinement fine-tuning}
\label{sec:method:loss:sum}
Eq.~\ref{eq:overall_loss} presents the overall training objective, in which the optional additivity term is multiplied by an indicator $\mathbb{I}$.
\begin{equation}
\mathcal{L}_{\text{overall}} = \mathcal{L}_{\text{recon}} + \mathcal{L}_{\text{remix}} + \mathcal{L}_{\text{absent}} + \mathbb{I}\cdot \mathcal{L}_{\text{add}}.
\label{eq:overall_loss}
\end{equation}
In practice, we use \citet{encodec}'s gradient balancer module, so the actual weighted sum is being done in a relative manner w.r.t the normalized gradients rather than summing the actual terms in the reported loss (App.~\ref{app:balancer}).

After training, a refinement stage further mitigates leakage and artifacts with \citet{encodec}'s discriminator based objectives that include adversarial training and feature matching losses.
We include these terms in conjunction with the terms in Eq.~\ref{eq:overall_loss} and fine-tune our stage-$1$ model using single-label examples for additional $50$k steps.

%% file: sections/results.tex
\section{Results}
\label{sec:results}

\subsection{Experimental setup}
\label{sec:setup}
\vspace{-4pt}

We evaluate \modelname{} on an internal held-out set and a curated subset of MoisesDB mapped to our taxonomy using song metadata. MoisesDB is fully disjoint from our corpus and serves as an out-of-distribution test set; it was never used for design, tuning or model selection, and our held-out set is artist-disjoint from training (App.~\ref{app:corpus}). Since the taxonomies differ (e.g., bowed contrabass is \emph{strings} in ours but \emph{bass} in MoisesDB), we sample tracks by stem activity and randomly select four-second segments until obtaining $>50$ candidates per stem. We manually verify and correct their labels where needed (App.~\ref{app:moises-subset}); the subset was fixed independently and prior to model evaluation. Our held-out set contains $2{,}640$ four-second segments, compared with $304$ for MoisesDB. As MoisesDB contains no sitar, its mean covers $11$ stems. We will release the segment list and stem mapping with the code~\footnote{The segment list and stem map are a JSON file containing relative paths, start times, and assigned labels.} (App.~\ref{app:seg_list}).

We report chunk-level \cSDR{} using \texttt{museval} v0.4.1,\footnote{\url{https://github.com/sigsep/sigsep-mus-eval}} which scores one-second windows and reports their median. Scores are in decibels, $10\log_{10}(\cdot)$, comparing reference energy to residual energy, with $0$ dB indicating equality. We compare against HTDemucs~\citep{demucs-ht}, SCNet~\citep{scnet}, BS-RoFormer~\citep{bs-roformer}, and Banquet~\citep{banquet-beyond4stems}, all retrained for the expanded stem count on the same corpus and schedule (App.~\ref{app:config}).
BS-RoFormer uses one mask estimator per target, increasing from $132$M parameters at $4$ stems to $329$M at \Kstems{}. HTDemucs uses its original loss, which performed best in our experiments. Training and inference complexities are reported in App.~\ref{app:compute}.

\subsection{Objective measures}
\label{sec:results:objective}
\label{sec:results:musdb}
\vspace{-4pt}

Table~\ref{tab:full12} reports \cSDR{} for all models.
The measured performance demonstrates a notable advantage for \modelname{} across all but pitched percussion in our internal held-out set, and all but \emph{keys} and \emph{wind} in MoisesDB; scoring $6.59$ dB mean \cSDR{} against $5.53$ for the closest baseline.
On MoisesDB, a song-clustered paired bootstrap places \modelname{} $+0.58$ dB above BS-RoFormer ($p = 0.026$, $95\%$ CI $[+0.09, +0.97]$; App.~\ref{app:ci}).
As specified in Sec.~\ref{sec:method:loss}, the last row of each block adds the refinement stage, which lifts the mean to $6.98$ and $4.61$ dB and gains on most stem types.
Two sparse stems are the exception: every model scores near $0$ dB on pitched percussion (PP) and sound effects (SFX).

\begin{figure}[t]
\vspace{-6pt}
\centering
\includegraphics[width=1\textwidth]{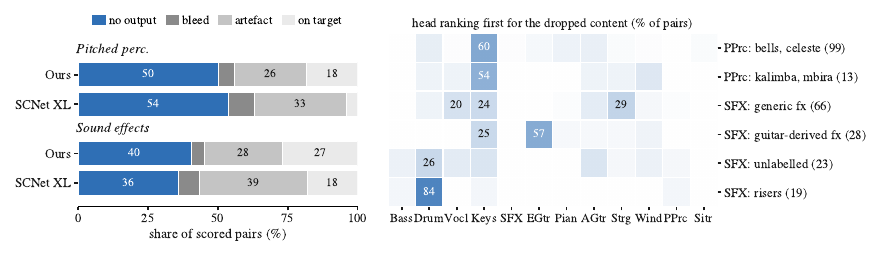}
\vspace{-18pt}
\caption{\textbf{Failures are dominated by silence and artifact-heavy outputs.}
\emph{Left}: fail-case analysis of our two weakest stems. Most failures produce either no output or artifacts;
direct bleeding from another present stem is less common.
\emph{Right}: where the content of a dropped stem ends up.
Each cell is the percentage of that group's content routed to a given slot.}
\label{fig:ppsfx}
\end{figure}

\subsubsection{Weak stems and data volume}
\label{sec:results:sparse}
To understand why PP and SFX collapse, we conduct a failure analysis, presented in Fig.~\ref{fig:ppsfx}, sorting every scored (window, slot) pair of the PP and SFX into one of four classes.
A pair is \emph{no output} when the estimate's energy falls more than $12$ dB below the reference stem's, about $6\%$ of it, so the slot is essentially silent.
Otherwise the estimate's STFT magnitude is fitted as a non-negative combination of the stems present in that window, the target's own reference together with the other stems of the mixture, which asks which real sources the output resembles.
The pair is then \emph{bleed} when the fit places more weight on the other stems than on the target, \emph{artifact} when the fit residual exceeds half the estimate's total magnitude, so the output matches no stem present, and \emph{on target} otherwise.

Fig.~\ref{fig:ppsfx} (left) shows that these stems mostly predict silence or suffer from added artifacts.
A score of $0.00$ dB therefore marks a silent output, not a partial separation.
When observing cases in which they do succeed, they separate as well as anywhere else, at medians of $13.01$ and $7.26$ dB, so the slot's median reflects collapse rather than separation quality.

The silence collapse is a routing failure and the energy survives in the other slots (Fig.~\ref{fig:ppsfx}, right): bells are routed predominantly to keys, guitar-derived effects to electric guitar, risers to drums.
Both slots are too wide rather than too thin, each collecting content whose salient timbre another slot owns.
Where the timbre is distinct the stem is separated successfully: vinyl, scratches and tape hiss reach $6.20$ dB, the most buried group we measure.
Scarcity alone does not explain the collapse: sitar, our rarest stem, reaches $3.17$ dB on $13.9$ activated hours, close to the $3.99$ dB of strings, which is nine times more frequent, whereas pitched percussion collapses on $51.5$ activated hours. The same pattern holds across models, so we attribute the collapse to how the target is defined.

\begin{wrapfigure}{r}{0.40\textwidth}
\centering
\includegraphics[width=0.40\textwidth]{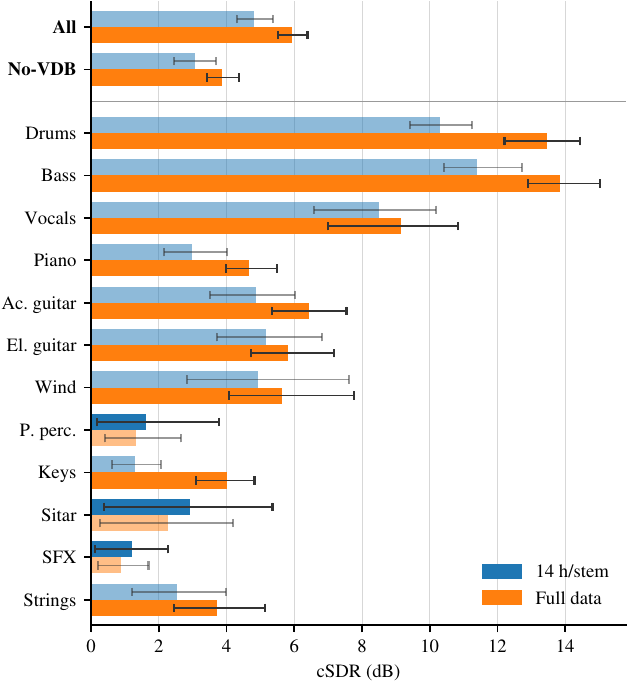}
\vspace{-16pt}
\caption{\textbf{Equal data does not change which stems are easier to separate.} \cSDR{} (dB) on the internal held-out set, $14$\,h/stem vs.\ full data, with $95\%$ CIs; the darker bar marks the higher score.}
\label{fig:balanced}
\vspace{-10pt}
\end{wrapfigure}
These observations suggest that a stem's spectral profile matters more for its separability than how much data it has. In our corpus, however, the two are confounded, so we test this hypothesis in a controlled experiment that removes the data imbalance. We limit every stem to $\sim$14 activated hours, the most that sitar allows. As this leaves many examples with only a few stems, we raise the random mixing probability $p_{\mathrm{mix}}$ from $10\%$ to $30\%$, and always add random stems to examples left with a single stem. We train a smaller \modelname{} variant ($46$M parameters) on this subset, and the same architecture on the full corpus for comparison, with batch size and learning rate halved for the smaller set (App.~\ref{app:balanced}).

Fig.~\ref{fig:balanced} compares the two. Equalizing the data lowers the mean from $5.94$ to $4.81$ dB, but does not change which stems are easy: bass, drums and vocals lead under both regimes ($8.52$--$11.39$ dB with $14$ hours, $9.15$--$13.84$ dB with the full data), ahead of every other stem ($1.21$--$5.16$ and $0.90$--$6.45$ dB). The gap between the two groups narrows only from $8.3$ to $7.0$ dB. The largest drops are on bass and drums, the stems that lose the most data, and on keys, whereas pitched percussion keeps its $\sim$1.5 dB despite going from $51.5$ activated hours in our corpus to about $14$. Data volume thus shifts how well a stem separates, but not which stems are easy.

\subsubsection{Silence and leakage}
\label{sec:results:silence}
Energy-ratio metrics such as \cSDR{} are undefined when the reference is silent, which is the common case once most targets are absent from most excerpts.
We therefore also measure the predicted energy at silence (PES; \citealp{weakly-informed-pes,pes-eps-lyrics}) on MoisesDB, together with thresholded miss and false-activation rates at $-60$ dBFS (App.~\ref{app:silence}, Table~\ref{tab:silence}); its counterpart EPS is undefined here, as no system emits exactly silent frames. Levels in dBFS are relative to digital full scale (largest amplitude a digital signal can hold), so $0$ dBFS is the maximum amplitude and $-60$ dBFS is $0.1\%$ of it.
De-Mix reduces leakage into silent stems: relative to the Fusion-only model of Table~\ref{tab:abl-arch}, PES drops by $5.3$ dB and false activations from $22.6\%$ to $14.5\%$, at an unchanged miss rate.
Against BS-RoFormer the result is mixed: \modelname{} misses active content no more often ($7.3\%$ vs.\ $7.8\%$), but leaves a faint residual in silent frames, at about $-68$ vs.\ $-74$ dBFS (PES $-21.2$ vs.\ $-27.6$ dB). Despite these slight differences, music professionals still rate \modelname{} better on bleeding (Sec.~\ref{sec:results:human}).

\subsection{Subjective study}
\label{sec:results:human}
\begin{figure}[!t]
\centering
\includegraphics[width=0.99\textwidth]{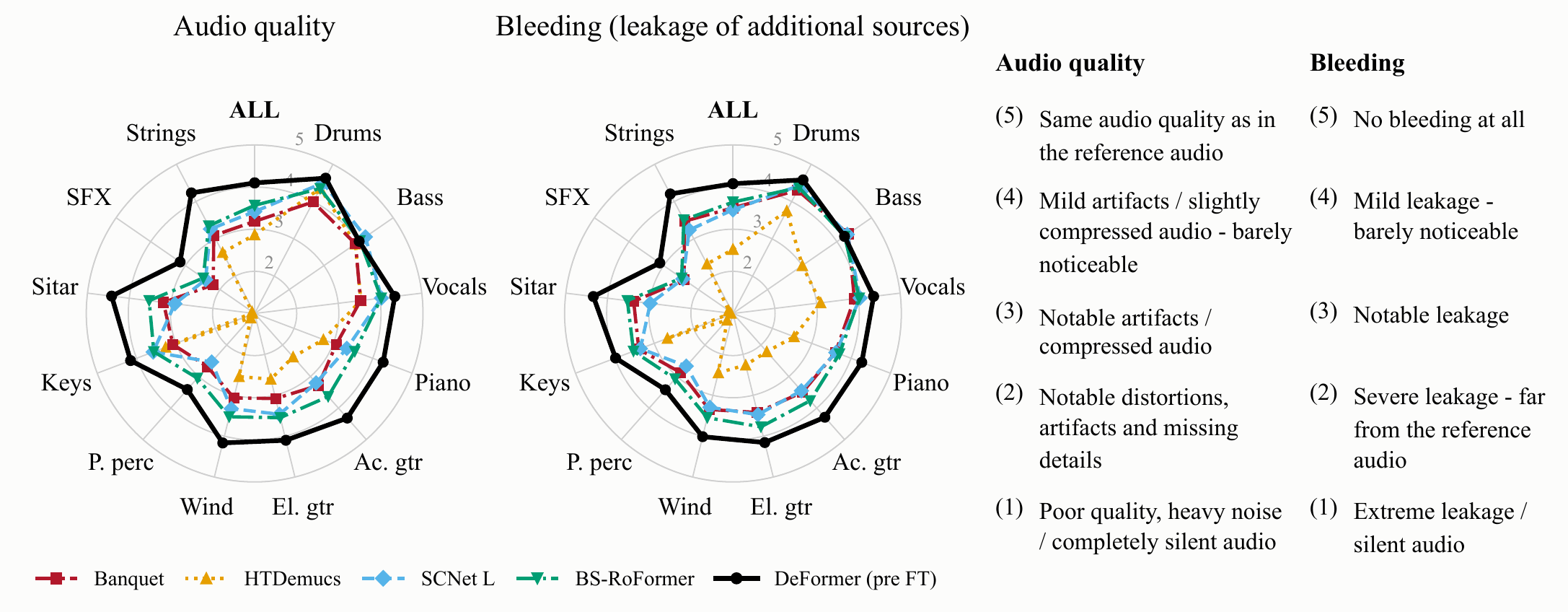}
\caption{Blind subjective study.
A rater was given a reference stem and an estimated stem, and was asked to score \emph{Audio Quality} and \emph{Bleeding} on a scale of $1$-$5$.
Calibration point instructions could be found on the right side of the figure.
\modelname{} scored notably higher on both categories for most stems, suggesting that it has less artifacts and source bleed in the generated stems.
}
\label{fig:human}
\end{figure}

The \cSDR{} measure rewards waveform agreement, impacted notably by the more energetic components of the spectrum, and could also demonstrate median collapse as happened in SFX and PP.
Human listeners would be more sensitive to higher frequency absence than the \cSDR{} measurement, which would be perceptually associated with added artifacts, loss of texture and finer timbral details the objective metric could overlook.
For this reason, we conduct a subjective evaluation on $50$ segment anchors per stem drawn at random from MoisesDB's subset, with segments added from our held-out set to include \emph{sitar} as well, $600$ in total.
\modelname{} is rated on the pre-refinement checkpoint to match the other models' training configuration.
We asked annotators to rate \emph{Audio Quality}, and \emph{Bleeding} (adjacent source leakage) on a scale of $1$-$5$ (higher is better), with calibration instructions and examples (Fig.~\ref{fig:human}, App.~\ref{app:listening}).
$80$ people with professional music production backgrounds rated the segments, each segment $5$ times, so every stem$\times$ model has $250$ ratings.

\begin{table}[t]
\caption{Architecture ablation, highlighting the contribution of our proposed components on the internal held-out set, \cSDR{} (dB).
Starting from SCNet~L ($53$M) and its scaled-up variant SCNet~XL ($348$M), both trained with our losses, adding the Fusion module gains $+0.34$ dB and adding De-Mix on top a further $+0.96$ dB ($+1.30$ dB in total), at under half the parameters. The same configurations on MoisesDB are reported in Table~\ref{tab:abl-moises} (App.~\ref{app:abl-moises}).
}
\label{tab:abl-arch}
\centering
\footnotesize \setlength{\tabcolsep}{2.0pt}
\resizebox{\textwidth}{!}{%
\begin{tabular}{lc*{14}{c}}
\toprule
Configuration & Size (M) & All & no-VDB & Bass & Drum & Vocl & Keys & SFX & EGtr & Pian & AGtr & Strg & Wind & PPrc & Sitr \\
\midrule
SCNet~L (paper loss)                                                                    & $53$ & $5.12$\ciint{4.72}{5.65} & $2.80$ & $13.71$ & $13.64$ & $8.93$ & $3.28$ & $0.29$ & $4.45$ & $3.46$ & $5.63$ & $2.68$ & $4.01$ & $0.12$ & $1.26$ \\
\quad \quad $+$ our losses (w.o $\mathcal{L}_{add}$)                                                      & $53$ & $5.26$\ciint{5.07}{5.43} & $2.90$ & $14.40$ & $13.85$ & $8.83$ & $3.62$ & $0.19$ & $4.66$ & $3.62$ & $5.91$ & $2.61$ & $4.09$ & $0.03$ & $1.33$ \\
\midrule
\quad scaled up (SCNet~XL, own loss)                                                 & $348$ & $5.20$\ciint{4.75}{5.71} & $2.80$ & $14.50$ & $14.25$ & $8.44$ & $3.34$ & $0.35$ & $4.70$ & $3.91$ & $5.85$ & $2.34$ & $3.47$ & $0.02$ & $1.25$ \\
\quad \quad $+$ our losses (w.o $\mathcal{L}_{add}$)                                               & $348$ & $5.33$\ciint{5.12}{5.51} & $3.00$ & $14.09$ & $13.76$ & $9.15$ & $3.43$ & $0.20$ & $4.54$ & $3.86$ & $5.71$ & $2.77$ & $4.55$ & $0.04$ & $1.90$ \\
\quad \quad \quad $+$  swap to Fusion               & $332$ & $5.67$\ciint{5.19}{6.28} & $3.22$ & $15.15$ & $14.62$ & $9.32$ & $3.81$ & $0.36$ & $5.10$ & $4.22$ & $6.36$ & $2.95$ & $4.38$ & $0.05$ & $1.78$ \\
\quad \quad \quad \quad $+$ swap to De-Mix        & $156$ & \second{$6.63$}\ciint{6.08}{7.29} & \second{$4.18$} & \second{$16.19$} & $15.34$ & \second{$10.37$} & \best{$4.81$} & $0.32$ & \second{$6.16$} & $5.50$ & \second{$7.59$} & \best{$4.39$} & \second{$5.75$} & $0.09$ & $3.01$ \\
\quad \quad \quad \quad \quad $+$ add. loss (\modelname)                            & $156$ & $6.59$\ciint{6.34}{6.81} & $4.12$ & $16.12$ & \second{$15.47$} & \second{$10.37$} & \second{$4.76$} & \second{$0.42$} & $6.14$ & \second{$5.56$} & $7.37$ & $3.99$ & $5.59$ & $0.10$ & \second{$3.17$} \\
\quad \quad \quad \quad \quad \quad $+$ adv. FT                                                & $156$ & \best{$6.98$}\ciint{6.74}{7.21} & \best{$4.61$} & \best{$16.39$} & \best{$15.50$} & \best{$10.39$} & $4.65$ & \best{$0.44$} & \best{$7.96$} & \best{$5.96$} & \best{$7.71$} & \second{$4.30$} & \best{$6.38$} & $0.26$ & \best{$3.80$} \\
\midrule
Banquet                                                                                 & $25$ & $4.55$\ciint{4.40}{4.71} & $2.44$ & $12.72$ & $12.20$ & $7.69$ & $2.93$ & $0.24$ & $3.72$ & $3.21$ & $4.65$ & $2.35$ & $3.46$ & \second{$0.29$} & $1.15$ \\
\quad \quad $+$  scaled up                                                                         & $147$ & $4.56$\ciint{4.43}{4.72} & $2.37$ & $13.01$ & $12.50$ & $7.81$ & $2.83$ & $0.32$ & $3.32$ & $3.24$ & $4.42$ & $2.24$ & $3.04$ & \best{$0.36$} & $1.57$ \\
\bottomrule
\end{tabular}%
}
\end{table}
The listening study agrees with the objective results: listeners rate \modelname{} above every baseline on both criteria.
With an average quality score of $4.10$\pmv{0.76} and bleeding score of $4.08$\pmv{0.75}, \modelname{} maintains a $\geq0.4$ score gap from the closest baseline which is \emph{BS-Roformer} with $3.57$\pmv{0.98} and bleeding score of $3.64$\pmv{0.97} respectively; demonstrating the least spread across rankings.
We further carried out a qualitative analysis, listening through the estimates of every model on the rated segments ourselves.
The cases we find hardest are shared by every system we inspected: two sources whose spectral ranges overlap, playing the same or nearly the same notes in sync, e.g. electric guitar and trumpet, which the taxonomy separates but the spectrum does not.
Specific to these ``hard'' examples, \emph{Banquet} shows less bleed than the other baselines, yet also introduces notable compression and distortions in the audio.
We attribute lower bleed in these cases to the exclusion of the mixture's information preservation from the training objective (single stem extraction); that said \modelname{} consistently shows less leakage and better quality than all other baselines over these ``hard'' cases.

\subsection{Ablation study}
\label{sec:results:ablations}

This sequential ablation measures the contribution of the complete Fusion and De-Mix module replacements while holding the training scheme fixed.
Table~\ref{tab:abl-arch} starts from SCNet~L, the model our design departs from, and adds one component at a time.
Neither scale nor the objective explains the leap over SCNet~L.
Scaling to $348$M parameters buys $0.08$ dB in the mean over the \Kstems{} slots, $5.12$ to $5.20$, and our training objective at that size a further $0.13$ dB.
Our components move the mean considerably further: Fusion alone reaches $5.67$ dB, and De-Mix on top of it $6.63$ dB at $156$M, under half the scaled-up parameter count.
This places the gain in the component design as the objective is held fixed across the table, so the components are measured against it rather than confounded with it.
Latent approximate additivity is the exception. It leaves the mean where it was, and we keep it for the recombination it buys downstream rather than for separation quality.
The refinement stage's gain (``+ adv. FT'' row, Sec.~\ref{sec:method:loss:sum}) on the internal split averages $+0.39$ dB and shifts confidence intervals up.
For completeness, the two bottom rows include a scaling experiment for Banquet, scaling it to a similar size as \modelname{}, which changes its mean by only $+0.01$ dB.
The gains transfer out of distribution: on MoisesDB, Fusion adds $+0.29$ dB and De-Mix a further $+0.69$ dB (Table~\ref{tab:abl-moises}; significance tests in App.~\ref{app:abl-moises}).

\begin{table}[t]
\vspace{-8pt}
\caption{\textbf{4-stem separation on MUSDB18-HQ and MoisesDB}, \cSDR{} (dB).
Sanity checks, not a ranking (most intervals overlap). \emph{Top}: public checkpoints trained on other data. \emph{Bottom}: trained on MUSDB18-HQ only (App.~\ref{app:musdb-controlled}). $^\dagger$Scores as reported in the original papers \citep{demucs-ht,scnet,bs-roformer}; MoisesDB not reported.
}
\label{tab:musdb4}
\label{tab:musdb-controlled}
\centering
\small
\setlength{\tabcolsep}{3pt}
\resizebox{0.85\textwidth}{!}{%
\begin{tabular}{l*{5}{c}*{5}{c}}
\toprule
 & \multicolumn{5}{c}{MUSDB18-HQ test} & \multicolumn{5}{c}{MoisesDB (4 stems)} \\
\cmidrule(lr){2-6}\cmidrule(lr){7-11}
Model & Bass & Drum & Vocl & Othr & All & Bass & Drum & Vocl & Othr & All \\
\midrule
\multicolumn{11}{l}{\emph{Public checkpoints (training data varies)}} \\
HTDemucs & $9.82$ & $10.03$ & $8.90$ & $6.45$ & $8.80$\ciint{7.93}{9.39} & $13.08$ & $11.23$ & $8.71$ & $7.21$ & $10.06$\ciint{9.32}{10.60} \\
SCNet~L & $10.88$ & $11.45$ & $10.73$ & $8.21$ & $10.31$\ciint{9.26}{11.01} & $13.68$ & $12.32$ & $9.88$ & $9.05$ & $11.23$\ciint{10.31}{11.95} \\
BS-RoFormer & $9.66$ & $11.68$ & $10.78$ & $8.10$ & $10.06$\ciint{9.28}{10.85} & $12.87$ & $12.53$ & $10.22$ & $8.24$ & $10.97$\ciint{10.08}{11.64} \\
\midrule
\multicolumn{11}{l}{\emph{Ours, trained on our internal corpus}} \\
Ours ($K=4$) & $10.51$ & $11.77$ & $10.09$ & $8.25$ & $10.16$\ciint{9.35}{10.82} & $13.90$ & $12.58$ & $9.92$ & $8.33$ & $11.18$\ciint{10.20}{11.98} \\
Ours ($K=$\Kstems{}) & $10.24$ & $11.71$ & $10.13$ & $7.16$ & $9.81$\ciint{8.99}{10.34} & $13.48$ & $12.30$ & $9.86$ & $7.88$ & $10.88$\ciint{9.97}{11.69} \\
\midrule\midrule
\multicolumn{11}{l}{\emph{Trained on MUSDB18-HQ only (no extra data)}; Baseline$^\dagger$ scores taken from their respective papers.} \\
HTDemucs$^\dagger$ & $8.48$ & $7.94$ & $7.93$ & $5.72$ & $7.52$ & -- & -- & -- & -- & -- \\
SCNet~L$^\dagger$ & $9.49$ & $10.98$ & $10.86$ & $7.44$ & $9.69$ & -- & -- & -- & -- & -- \\
BS-RoFormer$^\dagger$ & $11.31$ & $9.49$ & $10.66$ & $7.73$ & $9.80$ & -- & -- & -- & -- & -- \\
Ours ($K=4$) & $11.24$ & $10.46$ & $10.49$ & $8.05$ & $10.06$\ciint{8.82}{10.78} & $13.54$ & $11.47$ & $10.05$ & $8.87$ & $10.98$\ciint{9.93}{12.09} \\
\bottomrule
\end{tabular}}
\end{table}

The four-stem standard is not a target set \modelname{} emits directly, and rather than retrain it we ``fold'' it: vocals, drums and bass each keep their own slot, and the estimated waveforms of the remaining nine are summed into \emph{other}.
As a sanity check that \modelname{} reaches similar performance despite being trained on an entirely different dataset, Table~\ref{tab:musdb4} reports the measured \cSDR{} on MUSDB18-HQ and MoisesDB (folded into four stems) against the public baseline checkpoints; Banquet's was not available at the time of writing this manuscript.
On MUSDB18-HQ the folded model sits $1.01$ dB above HTDemucs and $0.25$ and $0.50$ dB below BS-RoFormer and SCNet~L, while training the same architecture natively on $4$ targets reaches $10.16$ dB, inside the CIs of both.
On MoisesDB, the native and folded models ($11.18$, $10.88$ dB) are on par with SCNet~L and BS-RoFormer ($11.23$, $10.97$), with highly overlapping intervals.
As a further sanity test, we train \modelname{} ($K=4$) on MUSDB18-HQ alone (Table~\ref{tab:musdb4}, bottom; App.~\ref{app:musdb-controlled}): it reaches $10.06$ dB on the MUSDB18-HQ test set, in the range that SCNet~L and BS-RoFormer report with the same training data ($9.69$, $9.80$ dB), and $10.98$ dB on MoisesDB, on par with public checkpoints trained on substantially more data (Table~\ref{tab:musdb4}, top).
\enlargethispage{2\baselineskip}
The comparison we can make within one data mix is the fold itself, with average $-0.35$ dB against native $4$-stem training, most of it in \emph{other}, the one slot the fold constructs rather than reads off a head ($7.16$ vs $8.25$ dB).

%% file: sections/conclusion.tex
\section{Conclusion}

We introduced \modelname{}, a music source separation model which separates a given stereo mixture into \Kstems{} stem tracks. We analyzed what makes separation beyond the four-stem convention hard: spectrally overlapping targets under sparse, skewed supervision, whose weakest stems collapse to silence or are routed to timbrally similar stems.
\modelname{} addresses this entanglement by letting per-stem streams interact explicitly, attending to one another at the bottleneck (De-Mix) and to the mixture through the skip connections (Fusion) before a shared decoder.
Under a fixed training objective these components improve mean \cSDR{} by $1.30$ dB at under half the parameters, and expert listeners rate \modelname{} highest for audio quality and freedom from source bleeding.
We release our checkpoints together with a reproducible \Kstems{}-stem evaluation on MoisesDB.

Sound effects and pitched percussion remain challenging. Distinct sources such as \emph{sitar} separate well even with limited data, whereas spectrally overlapping sources exhibit output collapse, cross-target leakage, or incomplete source assignment across competing stems. These failure modes suggest that broad categories may benefit from partitioning by timbral profile rather than instrument name. We leave this re-annotation and retraining, along with further regularization, to future work.

%% file: sections/statements.tex
\section*{Ethics Statement}

This work relies on two kinds of human participation: the annotation of the training corpus and the listening study of Sec.~\ref{sec:results:human}.
Sourcing and annotation were carried out by external vendors on a platform we provided, against a target profile of music professionals: at least one year of industry experience in music production, a bachelor's degree or higher in music production or composition (with five or more years of industry experience alongside a bachelor's degree), five or more years of industry experience in music composition, or work as a music instructor with more than ten years of experience or in an academic or professional teaching setup.
Eligibility against that profile was verified before any annotation took place.
Participants supplied judgements about audio material only, and all ratings are reported in aggregate.
The audio examples on our samples page are drawn from our held-out set.
Code and model checkpoints will be released upon acceptance to support further research.

\section*{Reproducibility Statement}

The architecture is specified in Sec.~\ref{sec:method:arch} and App.~\ref{app:arch}, the objective in full in App.~\ref{app:objective}, and the mixture construction, sampler, optimization settings, schedule and gradient balancer in App.~\ref{app:config}.
The evaluation protocol, including the two test sets, the per-slot statistic and the bootstrap procedure behind every interval we report, is given in App.~\ref{app:ci}; the corpus annotation protocol is given in App.~\ref{app:annotation} and the listening study protocol in App.~\ref{app:listening}.
Corpus splits and durations are given in App.~\ref{app:corpus}, the training and inference cost in App.~\ref{app:compute}, and the silence and leakage metrics in App.~\ref{app:silence}. The internal corpus is not released.
Code and model checkpoints will be released upon acceptance, together with the public MoisesDB segment list, our taxonomy mapping for it, the full $98 \rightarrow \Kfull{} \rightarrow \Kstems{}$ taxonomy, our scoring script and our predictions on it, so that the numbers in Tables~\ref{tab:full12} and~\ref{tab:musdb4} for the public sets can be recomputed end to end.

%% file: sections/appendix.tex
\section{Full instrument taxonomy}
\label{app:taxonomy}

\begin{table}[h]
\centering
\caption{\textbf{The full taxonomy and the fold onto the separation targets.}
All $98$ fine-grained training-taxonomy labels (underscores set as spaces), their \Kfull{} canonical families, and the \Kstems{} stem group each family folds into.
Rows are ordered by model slot, then canonical family.
The fold is total: no residual or \emph{other} slot.
The annotation interface (Fig.~\ref{fig:ui}) shows its own reference map; headings and examples differ, stem groups do not (App.~\ref{app:annotation}).}
\label{tab:taxonomy}
\scriptsize
\begin{tabular}{@{}llp{0.575\textwidth}@{}}
\toprule
Stem group & Canonical family & Fine-grained instrument labels \\
\midrule
drums         & drums                       & drum kit, drum machine, electric drums, taiko drum, 808, cymbal, gong, cowbell, snare, kick drum, toms, hi hat \\
              & percussion                  & bongo, conga, djembe, cajon, darbuka, dhol, hand drum, timbale, tambourine, shaker, hand clap, castanet, clave, ethnic percussion, timpani, triangle \\
\addlinespace
bass          & bass                        & electric bass, contrabass (plucked), overdrive electric bass, deep (sub) bass \\
\addlinespace
vocals        & vocals                      & male vocal, female vocal, choir, whistle \\
\addlinespace
piano         & piano                       & piano \\
\addlinespace
ac.\ guitar   & acoustic guitar             & acoustic guitar, nylon guitar, resonator guitar, mandolin, ukulele \\
              & plucked strings             & banjo, bouzouki, harp, harpsichord, koto, oud, qanun, dulcimer, zither \\
\addlinespace
el.\ guitar   & electric guitar clean       & clean electric guitar, pedal steel guitar, slide guitar \\
              & electric guitar distorted   & distortion guitar, overdrive guitar, fuzz guitar \\
\addlinespace
wind          & brass                       & trumpet, trombone, horn, tuba, sax \\
              & woodwinds                   & flute, clarinet, oboe, bassoon, duduk, ney, didgeridoo, ocarina \\
              & free reed                   & accordion, harmonica, bagpipe \\
\addlinespace
pitched perc. & pitched percussion          & bell, marimba, xylophone, vibraphone, glockenspiel, celesta, kalimba, musicbox, steel drum, chime, hang drum \\
\addlinespace
keys          & electric piano              & electric piano, fm piano, clavinet \\
              & organ                       & organ \\
              & synth                       & synthesizer, theremin \\
\addlinespace
sitar         & sitar                       & sitar \\
\addlinespace
sfx           & sfx                         & dj scratch \\
\addlinespace
strings       & strings                     & violin, viola, cello, erhu, pizzicato string, contrabass (bowed) \\
\bottomrule
\end{tabular}
\end{table}

The \Kstems{} separation targets are not the annotators' vocabulary.
Annotators work with $98$ fine-grained names, and were allowed to add a freeform text field.
Each family belongs to exactly one of \Kfull{} canonical families, and each family to exactly one of \Kstems{} model slots (stem groups).
The two maps therefore partition the $98$ labels over the \Kstems{} slots (Table~\ref{tab:taxonomy}).
The fold is total and no slot is trained on a residual: the targets are not $18$ families plus a trained \emph{other} slot.

Scoring against MUSDB18-HQ's four-stem references (Table~\ref{tab:musdb4}) needs a second, coarser fold from our \Kstems{} slots.
This fold is the identity on the three named sources (\emph{bass}, \emph{drums}, \emph{vocals}) and sums the remaining nine slots into \emph{other}.
Each MUSDB estimate sums its assigned slot outputs; nothing is discarded, and the four estimates still sum to the model's own remix.
Pitched percussion folds into \emph{other} rather than drums.
It is unclear whether MUSDB references count only the drum kit as the drums stem.

\section{Annotation protocol and interface}
\label{app:annotation}
\label{app:ui}

\begin{figure}[h]
\centering
\includegraphics[width=\textwidth]{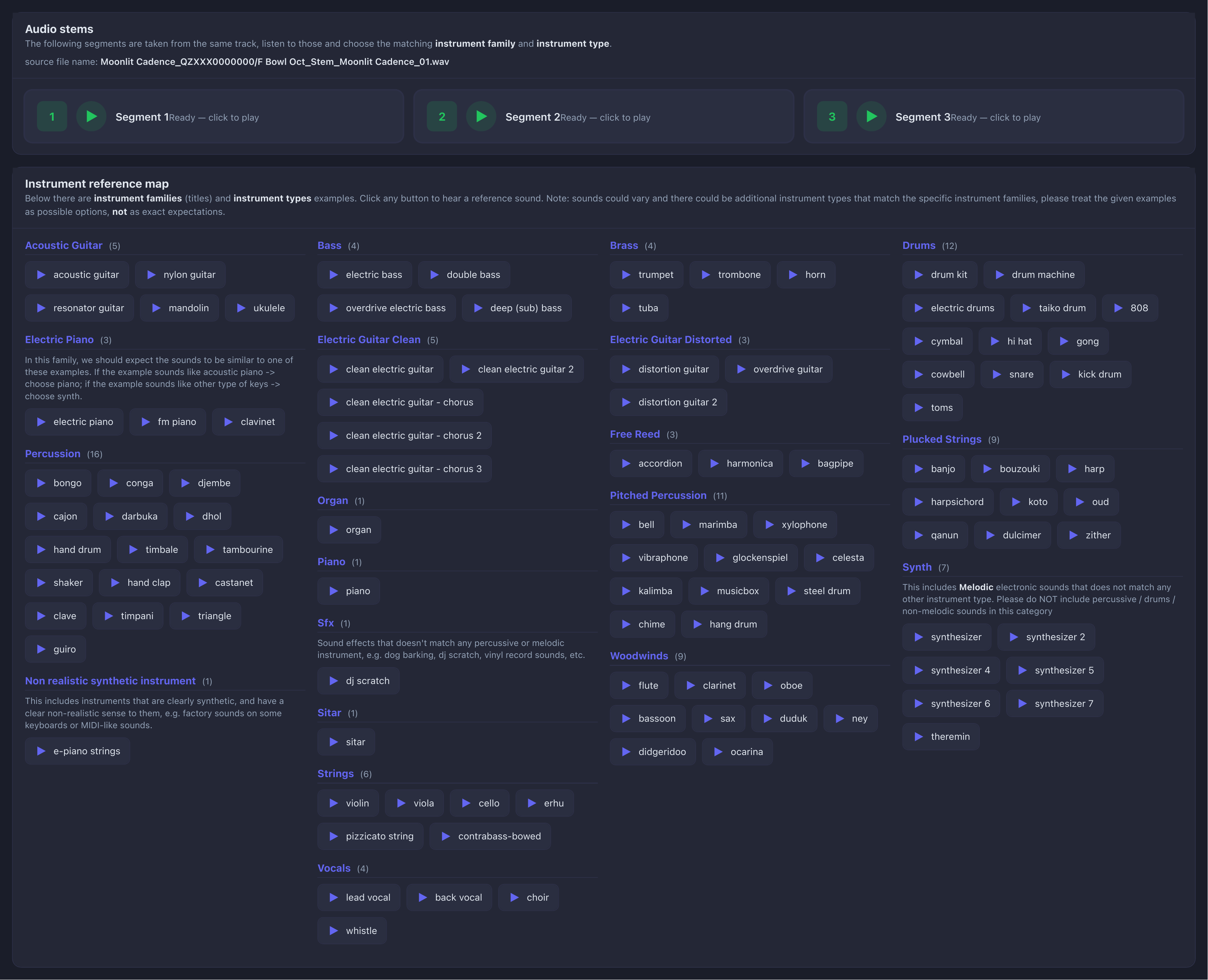}
\caption{\textbf{The stem annotation interface.}
An annotator labels one stem with the instrument families it contains.
Each example had 3 non-overlapping $5$ sec segments randomly drawn from activated regions.
Annotators chose an instrument family and a specific instrument type, with freeform text answers allowed.
Eq.~\ref{eq:soft-label} combines the three annotators' family sets.}
\label{fig:ui}
\end{figure}

Our data's stem tracks arrive with file names, not labels.
A few name themselves (``drums track''), but most stem families must be inferred or annotated.
A far larger corpus would absorb the resulting label errors.
At $15$k songs they land on the rarest families, which the expanded taxonomy exists to recover.
We therefore chose clean supervision over noisy supervision on the same $15$k songs.
The corpus was labeled by $397$ annotators with professional music production backgrounds.
Each stem was labeled independently by three annotators, who named both an instrument family and specific instruments within it.
Figure~\ref{fig:ui} shows the annotation UI, excluding the questions screen for the two.
Reference examples for every family cover the range of sounds an instrument can take.

The disagreement in Sec.~\ref{sec:data} is about which families a stem contains.
A single-winner majority vote is therefore the wrong rule.
Let $A_1, A_2, A_3$ be the three annotators' family sets.
We retain a family when at least two of them name it,
\begin{equation}
\mathcal{Y} \;=\; (A_1 \cap A_2) \,\cup\, (A_1 \cap A_3) \,\cup\, (A_2 \cap A_3) ,
\label{eq:soft-label}
\end{equation}
with $\mathcal{Y}$ the stem's label set.
It is multi-valued exactly when annotators split over what is audible, and empty when no two agree.
The 94.0\% in Sec.~\ref{sec:data} is the fraction of stems where Eq.~\ref{eq:soft-label} returns a non-empty set.
Both consensus rates are counted over families alone; the specific instrument is recorded with each label but does not enter Eq.~\ref{eq:soft-label}.

\section{Stem co-occurrence}
\label{app:cooccurrence}

\begin{figure}[t]
\centering
\includegraphics[width=0.78\textwidth]{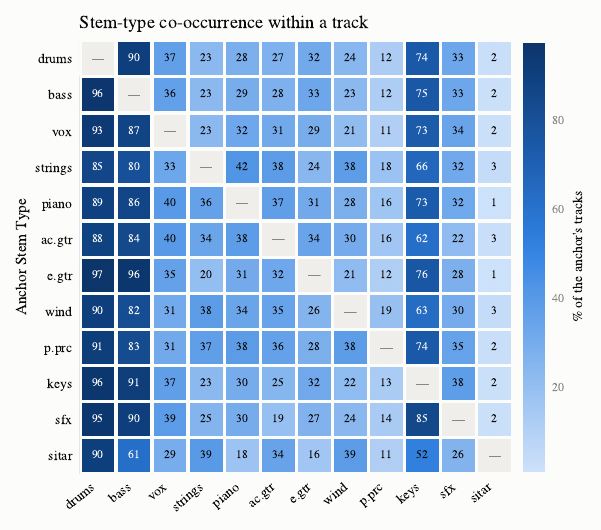}
\caption{\textbf{Stem-type co-occurrence within a track.}
Each cell gives $P(\text{column} \mid \text{row})$ over the $15{,}289$ songs: the share of row-type songs that also contain the column type.
The anchor's own column is excluded.
Rows do not sum to $100$: a song contributes to every column it contains.}
\label{fig:cooccurrence}
\end{figure}

The sampler faces a second constraint, easier to miss than rarity.
Co-occurrence between families is strongly asymmetric (Fig.~\ref{fig:cooccurrence}).
Of songs with electric guitar, $97.3\%$ contain drums; of songs with drums, only $31.5\%$ contain electric guitar.
For sitar the gap is starker still: $89.9\%$ against $2.1\%$.
Percentages are computed with respect to \emph{activated} segments.
The drums, bass and keys columns are near-saturated for every anchor family.
A rare family is therefore never seen in a sparse context: the common families almost always accompany it.
Its slot is always learned against a dense background, never against the near-isolated examples that would be easiest to fit.

\begin{figure}[t]
\centering
\includegraphics[width=0.52\textwidth]{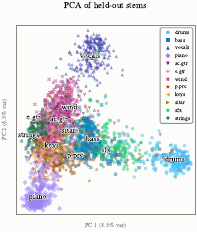}
\caption{\textbf{Held-out stems in the classifier embedding.}
First two principal components of the Fig.~\ref{fig:similarity} embedding, per individual held-out stem.
Drums and vocals occupy their own regions; the remaining families pile into one central mass.
The within-song similarity matrix of Fig.~\ref{fig:similarity} reports the same structure pairwise.
}
\label{fig:pca_heldout}
\end{figure}

\section{Architecture details and hyper-parameters}
\label{app:arch}

\subsection{Joint attention block and FIS-RoPE}
\label{app:arch:jab}

Each joint attention block (Fig.~\ref{fig:jab}a) attends over $m$ sequences at once while keeping them distinct.
Every sequence is normalized and projected to its own queries, keys and values.
The projections are concatenated along the token axis, one bidirectional attention runs over them, and the result is split back and fed to per-sequence feed-forward layers.
A rotary embedding \citep{su2024roformer} carries both positions, splitting the head dimension between the two axes (Fig.~\ref{fig:jab}b).
Frames at the same instant in different sequences therefore share their per-sequence position.
In De-Mix a linear map expands the deepest encoder scale into $K$ streams, each with its own projections and feed-forward weights.

\subsection{SD and SU blocks}
\label{app:arch:sdsu}

\begin{figure}[t]
\centering
\includegraphics[width=0.30\textwidth,trim=18.8pt 38.6pt 18.5pt 37.5pt,clip]{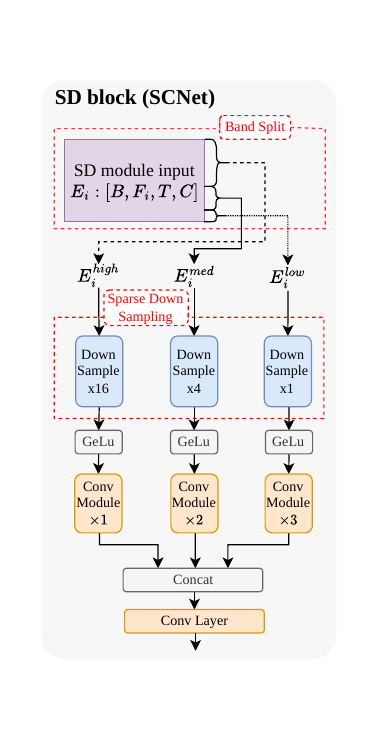}
\caption{SD block, after SCNet \citep{scnet}: bands are downsampled and convolved at their own rates, then concatenated.}
\label{fig:sd_block}
\end{figure}
The SD (sparse down-sample) and SU (sparse up-sample) blocks of Sec.~\ref{sec:method:arch} come from SCNet unchanged.
Both act on the complex spectrogram, compressing frequency only and never subsampling time.
An SD block (Fig.~\ref{fig:sd_block}) splits its input along frequency into low, mid and high bands by fixed proportions.
Each band then gets its own strided convolution: a $2$-D convolution confined to the frequency axis in kernel and stride, downsampling frequency at every frame.
The rates are deliberately unequal.
The low band passes at full resolution and the high band is compressed hardest, following SCNet's premise that information density decreases towards the top of the spectrum.
Each band next passes through its own stack of residual $1$-D convolutions along time, with frequency folded into the batch.
That stack is deepest for the band compressed least.
The bands are then concatenated along frequency and mixed by one $2$-D convolution over both axes.
An SU block mirrors this: per-band transposed convolutions of the same frequency-only geometry restore each band to its resolution before the matching SD block.
The bands are then trimmed to their original lengths and re-joined.

The SU block closing the decoder is its only per-slot component, and the only stem-dependent parameter downstream of De-Mix.
It holds $K$ independent sets of three transposed convolutions, one per band: $265{,}104$ parameters, $0.17\%$ of the model and $0.87\%$ of the decoder.
This adds no capacity.
The backbone already carries $K$ independent weight sets in its output layer, and $K$ layers of $C$ channels is parameter-identical to one layer of $KC$ channels.
Band boundaries stay shared, so the layer learns per-slot emphasis and filtering within a fixed split, not a frequency range.
Holding it per slot also breaks the tie between streams at initialization.
Under one shared output layer the $K$ streams start at a pairwise cosine of $0.99999$ and a per-slot RMS ratio of $1.00$: the same signal $K$ times over.
A U-Net output is dominated by the encoder skips, which every slot receives identically.
An additive per-slot embedding and a per-slot channel affine, both swept over their scale, act upstream of the skips and leave that cosine at $0.94$ or above.
The layer is nonetheless affine and reads a shared trunk, so it cannot itself separate: it makes the $K$ streams distinguishable, and De-Mix makes them distinct.

\subsection{Hyper-parameters}

Table~\ref{tab:arch-hparams} lists all architecture hyper-parameters for the reported run.
Folding the slots onto the batch axis lets the decoder share weights across slots at every stage but the last, whose per-slot output layer is described above.
Upstream, De-Mix tells the slots apart through its per-slot projections, feed-forward weights and slot embeddings.

\begin{table}[h]
\caption{Architecture hyper-parameters of \modelname{} for the reported run.}
\label{tab:arch-hparams}
\centering
\small
\begin{tabular}{lll}
\toprule
Stage & Hyper-parameter & Value \\
\midrule
Input      & Sample rate $f_s$                  & $44.1$\,kHz \\
           & Channels $c$                       & $2$ (stereo) \\
           & Training segment                   & $176{,}400$ samples ($4.0$\,s) \\
\midrule
Front-end  & FFT size / window                  & $4096$ / $4096$ \\
           & Hop size                           & $1024$ \\
           & Normalized STFT                    & yes \\
\midrule
Bands      & Band fractions (low, mid, high)    & $0.175$ / $0.392$ / $0.433$ \\
           & SD strides per band                & $1$ / $4$ / $16$ \\
           & SD kernels per band                & $3$ / $4$ / $16$ \\
           & Convolution depth per band         & $3$ / $2$ / $1$ \\
           & Compression factor                 & $4$ \\
           & Convolution kernel                 & $3$ \\
\midrule
Encoder    & Stage dims                         & $[4, 240, 480, 960]$ \\
\midrule
De-Mix     & Joint attention blocks             & $6$ \\
           & Slots $K$                          & \Kstems{} \\
           & Stream width $C_k$                 & $896$ \\
           & Slot embedding std                 & $0.02$ \\
           & Slot affine (FiLM) std             & $0.5$ \\
\midrule
Fusion     & Joint fusion                       & at every decoder stage \\
\midrule
Decoder    & Stage dims                         & $[960, 480, 240, 4]$ \\
           & Weights                            & shared across slots, all stages but the last \\
           & Final output layer                 & per slot, affine, $265$k params ($0.17\%$) \\
\midrule
Total      & Parameters                         & $155.79$M \\
\bottomrule
\end{tabular}
\end{table}

\section{Training configuration}
\label{app:config}

This appendix records the training configuration of the reported run.

\paragraph{Task and data.}
The model predicts $K = \Kstems{}$ slots in the row order of Table~\ref{tab:taxonomy}: drums, bass, vocals, piano, acoustic guitar, electric guitar, wind, pitched percussion, keys, sitar, sfx, strings.
Audio is stereo at $44.1$ kHz; training segments are $4.0$ s long.
The generator has $155{,}789{,}552$ trainable parameters.

\paragraph{Optimization.}
We use AdamW with $\beta = (0.9, 0.99)$, $\epsilon = 10^{-8}$, no weight decay and peak learning rate $3 \times 10^{-4}$.
The schedule warms up over $2{,}000$ steps, holds, then decays as a cosine to zero from step $100{,}000$, and the run reached its full $150{,}000$ optimizer steps.
Gradients are clipped to a maximum norm of $1.0$.
Forward and backward passes run under \texttt{bfloat16} autocast with no loss scaler, and no exponential moving average is kept over the weights.

\paragraph{Memory usage of the spectral terms.}
$\ell_\text{mel}$ and $\ell_{\mathrm{cstft}}$ dominate the memory use of the objective, since both are evaluated over $B \times K$ rows.
We therefore evaluate $\ell_1$ on every present slot but the two spectral terms on a uniform sample of two slots per example.
Each term is normalized over the rows it saw, not over a common count.
Present rows are further down-weighted by $\min(1, \tau / \mathcal{L})$ for a per-family threshold $\tau$, bounding an outlier row without discarding it.

\paragraph{Balancer weights.}
The buckets of Eq.~\ref{eq:balancer} take $\ell_1$ at $1.0$, $\ell_\text{mel}$ at $1.0$, $\ell_{\mathrm{cstft}}$ at $2.0$, $\mathcal{L}_{\mathrm{absent}}$ at $0.14$, $\mathcal{L}_{\mathrm{remix}}$ at $1.0$ and $\mathcal{L}_{\text{add}}$ at $0.5$.
They sum to $5.64$, so each term's share of an update is its weight over that total, and $\ell_{\mathrm{cstft}}$ alone takes $35\%$.
Unwanted terms are dropped from the bucket set rather than passed in at zero.
The balancer normalizes over the weights it is handed, so a zero bucket would dilute the rest.
The reference norm is $N = 1.0$ per batch item, and the moving average over $\lVert g_b \rVert$ has decay $0.999$.

\paragraph{Outlier trimming.}
The threshold $\tau$ above is a running statistic, not a setting.
At each step it takes the $0.95$ quantile of the family-normalized per-row losses across all ranks, applied one step stale.
The per-family and pooled medians that normalization divides by are tracked by a moving average of decay $0.99$, roughly a hundred steps of memory.
Trimming is off for the first $500$ steps and waits for $200$ observations of a family before acting.
At most $4{,}096$ rows enter the quantile, and over the reported run $\tau$ settled near $3.5$.

\paragraph{Sampling.}
An activated-window sampler assembles every example rather than taking one whole from a track.
It draws the anchor uniformly over stem type, so rare families anchor as often as common ones.
The window falls uniformly in time inside that anchor's activated regions, so a sparse one-shot part is never sampled as silence.
Every other stem of the same track whose activity meets the window joins the mixture, with no minimum overlap and at most $20$ stems per example.
The stem count is thus what the recording supplies.
No same-slot stems are summed into one reference.
Slots the track leaves empty are topped up with probability $p_{\mathrm{mix}} = 0.10$.
The number of slots to fill is drawn uniformly, and each takes a stem from a track the mixture does not already use.
Every added stem is cropped on its own activated regions, so it enters where it is genuinely playing.
Activated regions come from a spectral detector over a $2048$-point STFT with hop $1024$.
A frame is active within $35$ dB of the stem's own peak and above a floor of $-60$ dBFS.
Regions less than $2.0$ s apart are merged; those shorter than $0.25$ s are dropped.
Two further augmentations apply.
A time stretch alters $25\%$ of examples, by a factor drawn from $[0.8, 0.9] \cup [1.1, 1.2]$.
A leading or trailing silence of $0.05$ to $0.5$ s pads $10\%$ of them.

\subsection{Gradient balancer}
\label{app:balancer}

Eq.~\ref{eq:overall_loss} reads as a weighted sum, but we never form it.
Its terms are not commensurable: a leakage ratio and a complex-spectral distance differ by orders of magnitude.
Their relative sizes also drift, so fixed weights buy a different trade-off late in training than at the start.
The trade-off at stake is the one skew threatens: how much of each update pushes present slots towards their references against how much pushes absent slots towards silence.
Under a plain weighted sum, that balance follows the magnitudes the terms happen to take, and hence how many slots each mixture fills.
A weight is thus a quantity we set, not one tuned against a loss magnitude, and no term needs normalizing by the energy of its target.

Every term of Eq.~\ref{eq:overall_loss} is a function of a single tensor $y$, the stacked per-slot estimates.
Whenever $\mathcal{L}_{\text{add}}$ is active, the decoded latent sum $\hat{\omega}_{\Sigma}$ is appended as one further row.
With $g_b = \partial \mathcal{L}_b / \partial y$, the balancer forms
\begin{equation}
G \;=\; \sum_{b \in \mathcal{B}} N \,
\frac{g_b}{\operatorname{EMA}\!\left( \lVert g_b \rVert \right)} \,
\frac{\alpha_b}{\sum_{b' \in \mathcal{B}} \alpha_{b'}}
\label{eq:balancer}
\end{equation}
and backpropagates $G$ into the model parameters, where $\operatorname{EMA}$ is an exponential moving average over updates and $N$ a reference norm.
The balancer is active in the reported run.
Each term is therefore stripped of its own scale and reinjected at the ratio $\alpha_b / \sum_{b'} \alpha_{b'}$, its share of the gradient reaching the model, whatever scale $\mathcal{L}_b$ takes.
A share of the update is not a multiplier on a loss value, so no scalar total is meaningful: we report the individual terms, not a summed objective.

\section{Additional results}
\label{app:results}

\subsection{Confidence intervals}
\label{app:ci}

To save width Table~\ref{tab:full12} carries a song-clustered interval on \emph{All} only; Table~\ref{tab:ci} reports descriptive window-resampled intervals for every slot.
Each bootstrap uses $4{,}000$ replicates at a fixed seed and the $2.5$th and $97.5$th percentiles.
For the per-slot intervals in Table~\ref{tab:ci}, we draw windows with replacement and recompute each slot median and the \emph{All} that follows from them.
The resampling unit is the window rather than the (window, slot) pair, so a window enters or leaves a replicate with all of its slots at once, and the slot intervals along a row therefore describe the same resampled sets and can be read against each other.
That unit treats windows as independent, which they are not: windows of one song share instrumentation, mix and difficulty.
For the primary intervals we therefore use the song as the unit, so that a drawn song brings all of its windows with it.
Overlapping marginal intervals do not establish that two systems are on par, since all systems are scored on the same windows and their errors correlate. For comparisons between systems we therefore use a paired bootstrap: each replicate draws songs with replacement and recomputes the difference in \emph{All} between the two systems on the same windows. On MoisesDB, \modelname{} exceeds BS-RoFormer by $+0.58$ dB under this test ($p = 0.026$).

\begin{table}[h]
\caption{\textbf{Bootstrap confidence intervals on \cSDR{}.}
Point estimate and $95\%$ interval per slot for the methods of Table~\ref{tab:full12}, with the best point estimate in each row in bold.
Slot names are abbreviated as in Table~\ref{tab:full12}.
\emph{All} is the mean over slot medians: eleven slots on MoisesDB, which contributes no sitar material, and all \Kstems{} on the internal set.}
\label{tab:ci}
\centering
\footnotesize
\resizebox{\textwidth}{!}{%
\begin{tabular}{lcccccc}
\toprule
 & Banquet ($25$M) & HTDemucs ($42$M) & SCNet~L ($53$M) & BS-RFrmr ($329$M) & Ours ($156$M) & Ours ($+$ adv FT) \\
\midrule
\multicolumn{7}{l}{\emph{MoisesDB}} \\
\quad All & $2.95$ {\scriptsize$[2.83,\,3.09]$} & $2.10$ {\scriptsize$[2.04,\,2.16]$} & $3.62$ {\scriptsize$[3.46,\,3.80]$} & $3.82$ {\scriptsize$[3.61,\,4.09]$} & $4.40$ {\scriptsize$[4.19,\,4.74]$} & $\mathbf{4.61}$ {\scriptsize$[4.37,\,4.97]$} \\
\quad no-VDB & $0.60$ {\scriptsize$[0.51,\,0.75]$} & $0.19$ {\scriptsize$[0.15,\,0.24]$} & $1.03$ {\scriptsize$[0.87,\,1.19]$} & $1.52$ {\scriptsize$[1.29,\,1.84]$} & $1.74$ {\scriptsize$[1.53,\,2.11]$} & $\mathbf{1.97}$ {\scriptsize$[1.72,\,2.41]$} \\
\quad Bass & $11.17$ {\scriptsize$[10.56,\,11.56]$} & $8.88$ {\scriptsize$[8.62,\,9.32]$} & $12.20$ {\scriptsize$[11.73,\,12.89]$} & $11.35$ {\scriptsize$[10.78,\,11.69]$} & $13.41$ {\scriptsize$[12.81,\,14.13]$} & $\mathbf{13.69}$ {\scriptsize$[13.11,\,14.20]$} \\
\quad Drum & $9.84$ {\scriptsize$[9.36,\,10.24]$} & $7.91$ {\scriptsize$[7.58,\,8.25]$} & $11.35$ {\scriptsize$[10.83,\,11.82]$} & $10.47$ {\scriptsize$[10.14,\,10.97]$} & $11.92$ {\scriptsize$[11.34,\,12.43]$} & $\mathbf{12.13}$ {\scriptsize$[11.50,\,12.55]$} \\
\quad Vocl & $6.64$ {\scriptsize$[6.39,\,6.98]$} & $4.76$ {\scriptsize$[4.32,\,5.05]$} & $8.07$ {\scriptsize$[7.67,\,8.49]$} & $8.04$ {\scriptsize$[7.68,\,8.44]$} & $9.15$ {\scriptsize$[8.75,\,9.51]$} & $\mathbf{9.19}$ {\scriptsize$[8.81,\,9.58]$} \\
\quad Keys & $0.28$ {\scriptsize$[0.16,\,0.45]$} & $0.30$ {\scriptsize$[0.19,\,0.37]$} & $0.66$ {\scriptsize$[0.34,\,0.94]$} & $\mathbf{1.39}$ {\scriptsize$[1.14,\,1.75]$} & $0.99$ {\scriptsize$[0.70,\,1.38]$} & $0.90$ {\scriptsize$[0.61,\,1.41]$} \\
\quad SFX & $0.00$ {\scriptsize$[0.00,\,0.02]$} & $0.00$ {\scriptsize$[0.00,\,0.00]$} & $0.13$ {\scriptsize$[0.06,\,0.38]$} & $0.12$ {\scriptsize$[0.05,\,0.35]$} & $\mathbf{0.33}$ {\scriptsize$[0.08,\,0.77]$} & $0.20$ {\scriptsize$[0.02,\,0.85]$} \\
\quad EGtr & $1.28$ {\scriptsize$[1.05,\,1.82]$} & $0.43$ {\scriptsize$[0.26,\,0.62]$} & $1.83$ {\scriptsize$[1.61,\,2.14]$} & $2.75$ {\scriptsize$[2.10,\,3.33]$} & $2.89$ {\scriptsize$[2.42,\,3.57]$} & $\mathbf{3.47}$ {\scriptsize$[2.86,\,4.25]$} \\
\quad Pian & $0.90$ {\scriptsize$[0.58,\,1.05]$} & $0.17$ {\scriptsize$[0.06,\,0.38]$} & $1.39$ {\scriptsize$[1.00,\,1.70]$} & $1.95$ {\scriptsize$[1.60,\,2.28]$} & $\mathbf{2.42}$ {\scriptsize$[1.93,\,3.00]$} & $2.39$ {\scriptsize$[1.95,\,3.02]$} \\
\quad AGtr & $1.35$ {\scriptsize$[1.13,\,1.76]$} & $0.57$ {\scriptsize$[0.39,\,0.69]$} & $2.14$ {\scriptsize$[1.86,\,2.42]$} & $2.28$ {\scriptsize$[1.67,\,2.70]$} & $3.38$ {\scriptsize$[3.00,\,3.82]$} & $\mathbf{3.91}$ {\scriptsize$[3.36,\,4.45]$} \\
\quad Strg & $0.37$ {\scriptsize$[0.14,\,0.63]$} & $0.02$ {\scriptsize$[0.01,\,0.02]$} & $0.95$ {\scriptsize$[0.56,\,1.19]$} & $1.00$ {\scriptsize$[0.57,\,1.72]$} & $1.37$ {\scriptsize$[0.86,\,1.89]$} & $\mathbf{1.44}$ {\scriptsize$[0.88,\,1.81]$} \\
\quad Wind & $0.64$ {\scriptsize$[0.19,\,1.27]$} & $0.02$ {\scriptsize$[0.01,\,0.18]$} & $1.09$ {\scriptsize$[0.30,\,2.05]$} & $2.64$ {\scriptsize$[1.43,\,4.20]$} & $2.46$ {\scriptsize$[1.20,\,4.38]$} & $\mathbf{3.29}$ {\scriptsize$[1.98,\,4.66]$} \\
\quad PPrc & $0.00$ {\scriptsize$[0.00,\,0.05]$} & $0.01$ {\scriptsize$[0.00,\,0.01]$} & $0.02$ {\scriptsize$[0.01,\,0.02]$} & $0.01$ {\scriptsize$[0.00,\,0.43]$} & $0.08$ {\scriptsize$[0.03,\,1.20]$} & $\mathbf{0.14}$ {\scriptsize$[0.03,\,2.26]$} \\
\quad Sitr & -- & -- & -- & -- & -- & -- \\
\midrule
\multicolumn{7}{l}{\emph{Internal}} \\
\quad All & $4.55$ {\scriptsize$[4.40,\,4.71]$} & $2.36$ {\scriptsize$[2.25,\,2.46]$} & $5.26$ {\scriptsize$[5.07,\,5.43]$} & $5.53$ {\scriptsize$[5.36,\,5.71]$} & $6.59$ {\scriptsize$[6.34,\,6.81]$} & $\mathbf{6.98}$ {\scriptsize$[6.74,\,7.21]$} \\
\quad no-VDB & $2.44$ {\scriptsize$[2.28,\,2.62]$} & $0.48$ {\scriptsize$[0.42,\,0.56]$} & $2.90$ {\scriptsize$[2.68,\,3.07]$} & $3.38$ {\scriptsize$[3.21,\,3.60]$} & $4.12$ {\scriptsize$[3.83,\,4.38]$} & $\mathbf{4.61}$ {\scriptsize$[4.32,\,4.87]$} \\
\quad Bass & $12.72$ {\scriptsize$[12.43,\,13.14]$} & $9.66$ {\scriptsize$[9.40,\,9.97]$} & $14.40$ {\scriptsize$[13.99,\,14.78]$} & $13.37$ {\scriptsize$[12.98,\,13.79]$} & $16.12$ {\scriptsize$[15.75,\,16.49]$} & $\mathbf{16.39}$ {\scriptsize$[15.95,\,16.80]$} \\
\quad Drum & $12.20$ {\scriptsize$[11.79,\,12.60]$} & $9.50$ {\scriptsize$[9.16,\,9.97]$} & $13.85$ {\scriptsize$[13.49,\,14.35]$} & $13.15$ {\scriptsize$[12.73,\,13.51]$} & $15.47$ {\scriptsize$[15.04,\,15.94]$} & $\mathbf{15.50}$ {\scriptsize$[15.08,\,15.92]$} \\
\quad Vocl & $7.69$ {\scriptsize$[6.93,\,8.24]$} & $4.87$ {\scriptsize$[3.64,\,5.61]$} & $8.83$ {\scriptsize$[8.06,\,9.71]$} & $9.34$ {\scriptsize$[8.42,\,9.87]$} & $10.37$ {\scriptsize$[9.50,\,11.25]$} & $\mathbf{10.39}$ {\scriptsize$[9.46,\,11.40]$} \\
\quad Keys & $2.93$ {\scriptsize$[2.52,\,3.23]$} & $1.16$ {\scriptsize$[0.93,\,1.41]$} & $3.62$ {\scriptsize$[3.23,\,3.97]$} & $3.57$ {\scriptsize$[3.16,\,4.12]$} & $\mathbf{4.76}$ {\scriptsize$[4.33,\,5.33]$} & $4.65$ {\scriptsize$[4.24,\,5.14]$} \\
\quad SFX & $0.24$ {\scriptsize$[0.06,\,0.45]$} & $0.00$ {\scriptsize$[0.00,\,0.00]$} & $0.19$ {\scriptsize$[0.09,\,0.37]$} & $0.37$ {\scriptsize$[0.13,\,0.88]$} & $0.42$ {\scriptsize$[0.13,\,1.06]$} & $\mathbf{0.44}$ {\scriptsize$[0.21,\,1.31]$} \\
\quad EGtr & $3.72$ {\scriptsize$[3.00,\,4.54]$} & $0.33$ {\scriptsize$[0.09,\,0.57]$} & $4.66$ {\scriptsize$[3.85,\,5.30]$} & $4.98$ {\scriptsize$[4.42,\,5.61]$} & $6.14$ {\scriptsize$[5.47,\,6.74]$} & $\mathbf{7.96}$ {\scriptsize$[6.91,\,8.55]$} \\
\quad Pian & $3.21$ {\scriptsize$[2.86,\,3.71]$} & $0.36$ {\scriptsize$[0.12,\,0.76]$} & $3.62$ {\scriptsize$[3.10,\,4.00]$} & $4.27$ {\scriptsize$[3.91,\,4.55]$} & $5.56$ {\scriptsize$[5.05,\,6.06]$} & $\mathbf{5.96}$ {\scriptsize$[5.52,\,6.55]$} \\
\quad AGtr & $4.65$ {\scriptsize$[4.13,\,5.14]$} & $1.82$ {\scriptsize$[1.61,\,2.09]$} & $5.91$ {\scriptsize$[5.43,\,6.29]$} & $5.89$ {\scriptsize$[5.52,\,6.39]$} & $7.37$ {\scriptsize$[7.06,\,8.11]$} & $\mathbf{7.71}$ {\scriptsize$[7.18,\,8.41]$} \\
\quad Strg & $2.35$ {\scriptsize$[1.81,\,2.69]$} & $0.09$ {\scriptsize$[0.04,\,0.21]$} & $2.61$ {\scriptsize$[2.20,\,3.08]$} & $3.47$ {\scriptsize$[2.92,\,4.00]$} & $3.99$ {\scriptsize$[3.33,\,4.73]$} & $\mathbf{4.30}$ {\scriptsize$[3.76,\,5.00]$} \\
\quad Wind & $3.46$ {\scriptsize$[2.88,\,4.16]$} & $0.57$ {\scriptsize$[0.26,\,0.84]$} & $4.09$ {\scriptsize$[3.13,\,4.71]$} & $5.27$ {\scriptsize$[4.63,\,5.94]$} & $5.59$ {\scriptsize$[4.10,\,6.45]$} & $\mathbf{6.38}$ {\scriptsize$[5.10,\,7.29]$} \\
\quad PPrc & $\mathbf{0.29}$ {\scriptsize$[0.08,\,0.71]$} & $0.00$ {\scriptsize$[0.00,\,0.00]$} & $0.03$ {\scriptsize$[0.02,\,0.11]$} & $0.23$ {\scriptsize$[0.11,\,0.73]$} & $0.10$ {\scriptsize$[0.04,\,0.35]$} & $0.26$ {\scriptsize$[0.07,\,0.93]$} \\
\quad Sitr & $1.15$ {\scriptsize$[0.80,\,1.79]$} & $0.00$ {\scriptsize$[0.00,\,0.00]$} & $1.33$ {\scriptsize$[0.32,\,2.37]$} & $2.40$ {\scriptsize$[1.62,\,3.15]$} & $3.17$ {\scriptsize$[1.38,\,4.35]$} & $\mathbf{3.80}$ {\scriptsize$[2.33,\,4.55]$} \\
\bottomrule
\end{tabular}}
\end{table}

\subsection{Additivity of the latent space}
\label{sec:results:additivity}
Is the latent space itself additive, or is the decoder trunk merely close to linear?
Sec.~\ref{sec:method:loss} draws that distinction, and two residuals we log during training speak to it.
Both ask how well a sum reproduces the mixture.
Both are detached, taken over the present slots and normalized by the mixture's own $\ell_1$ norm.
The \emph{latent path} sums the slot latents and decodes once, $\lVert \hat{\omega}_\Sigma - \omega \rVert_1 / \lVert \omega \rVert_1$, with $\hat{\omega}_\Sigma$ the mean decoded latent sum of Eq.~\ref{eq:additivity}.
The \emph{waveform path} decodes each slot and sums afterwards, $\lVert \sum_{i \in \mathcal{P}} \hat{\omega}_{s_i} - \omega \rVert_1 / \lVert \omega \rVert_1$.
On held-out material the latent path reaches $0.0088$ against $0.136$ for the waveform path, and the decoded latent sum matches the mixture at $43.7$ dB SI-SDR.
The two share the present set $\mathcal{P}$ and the same $\lvert \mathcal{P} \rvert$ output-head biases, differing only in whether the latents are summed before or after the trunk.
That order-of-magnitude gap therefore measures one thing: how well a summed latent still decodes as the mixture, the property the recombination of Sec.~\ref{sec:method:loss} relies on.
It does not settle additivity on its own, because even a linear trunk $S$ leaves the cross terms $\mathrm{SU}_i(S(z_{s_j}))$, $i \neq j$, in the latent path.

\begin{figure}[t]
\centering
\includegraphics[width=0.75\textwidth]{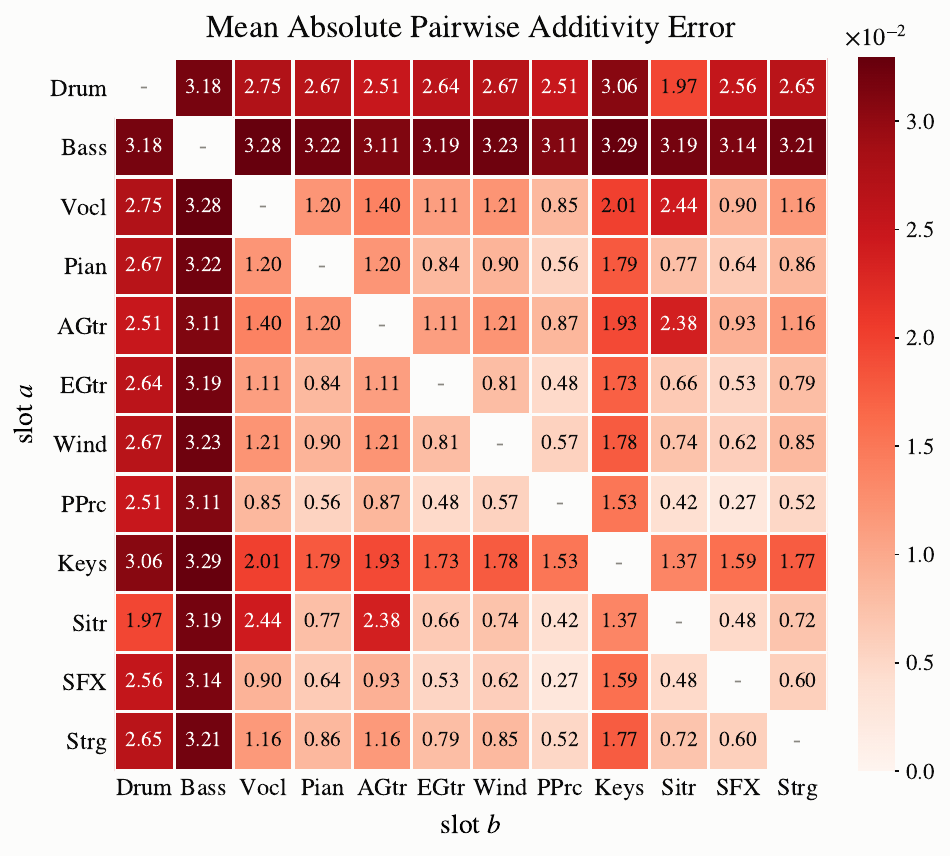}
\caption{\textbf{The latent space is approximately additive, but not pairwise.}
Cell $(k,j)$ is the mean of $\lvert \tfrac{1}{2}\big(\mathrm{Dec}_k(z_{s_k} + z_{s_j}) + \mathrm{Dec}_j(z_{s_k} + z_{s_j})\big) - \mathrm{Dec}_k(z_{s_k}) - \mathrm{Dec}_j(z_{s_j}) \rvert$ in units of $10^{-2}$, over the held-out segments of the internal split.
This is Eq.~\ref{eq:additivity} restricted to the two slots $k$ and $j$, so the figure measures the objective's own residual on a pair.
Exchanging $k$ and $j$ leaves the expression unchanged, so the matrix is symmetric.}
\label{fig:additivity}
\end{figure}

A pairwise test settles it, on the same quantity the objective trains.
Restricting Eq.~\ref{eq:additivity} to two slots gives $\tfrac{1}{2}\big(\mathrm{Dec}_k(z_{s_k} + z_{s_j}) + \mathrm{Dec}_j(z_{s_k} + z_{s_j})\big)$, whose target is the sum of the individual estimates, $\mathrm{Dec}_k(z_{s_k}) + \mathrm{Dec}_j(z_{s_j})$.
We take the mean $\ell_1$ distance between the two, pooled over the $66$ slot
pairs.
It comes to $2.62 \times 10^{-2}$, or $37.6\%$ of the mean mixture magnitude
(Fig.~\ref{fig:additivity}).
The space is therefore approximately additive in the sense the objective trains on, yet not in a per-set pairwise additivity manner over an arbitrary pair of slots.

\section{Listening study protocol}
\label{app:listening}

Sec.~\ref{sec:results:human} rates five systems on $600$ segments, $50$ per slot across the \Kstems{} slots.
A task pairs one estimate with its reference and asks for one property, \emph{Audio Quality} or \emph{Bleeding}, on the five-point scale calibrated beside Fig.~\ref{fig:human}.
Raters never see system identities, nor learn how many models we compare.
The order of systems within a segment is shuffled, and tasks go out first come first served, five raters each before the next opens.
A rater may therefore judge several systems on one segment, never side by side, and segment assignment is unbalanced by design.
We drop every rating the rater flagged for failed playback.
That flag is neither uniform nor purely a delivery problem.
Most flagged ratings fall on a near-silent render, usually HTDemucs: the model emitted nothing audible, and the rater reported what they heard.
Silence is the bottom rung of both scales, so scoring these ratings there is equally defensible.
We keep the dropping rule, which credits the baseline rather than our own margin.

\paragraph{Controls and exclusions.}
We plant controls with known intended ratings: a degraded reference copy (bottom of the quality scale) and a reference carrying a competing stem (bottom of the bleeding scale).
A rule fixed in advance drops any rater who placed too few controls near their intended score.
No rater triggered it.
Every usable rating enters the means, so Sec.~\ref{sec:results:human} involves no post hoc rater selection.

\section{The objective in full}
\label{app:objective}

\paragraph{Notation.}
Signals $\omega,\, \omega_{s_i},\, \hat{\omega}_{s_i}$ lie in $\mathbb{R}^{f_s d \times c}$: $d$ seconds of $c$-channel audio at sample rate $f_s$.
The reconstruction terms, Eqs.~\ref{eq:l1mel} and \ref{eq:cstft}, use two transforms of a signal $u$.
Both come from an $n$-point Hann-windowed STFT with hop $n/4$.
The first, $P_n(u) \in \mathbb{R}^{F \times T_n}$, is the mel-filterbank power spectrogram over $F = 64$ bands at $n_0 = 1024$, averaged over rows.
The second, $X_n(u) \in \mathbb{C}^{C \times F_n \times T_n}$, is the corresponding complex STFT.

\paragraph{Grouping multi-slot stems.}
A multi-label stem cannot be paired slot by slot: the per-slot references would sum to more than the mixture.
We therefore group over connected components of the bipartite stem--slot graph, whose edges mark where a stem's label folds into a slot.
For a component with stem set $A$ and slot set $S_A$, we sum estimates and stems separately,
\begin{equation}
\hat{u}_A = \sum_{s \in S_A} \hat{\omega}_{s},
\qquad
u_A = \sum_{k \in A} \omega_{k},
\label{eq:grouping}
\end{equation}
and evaluate every term of Eq.~\ref{eq:overall_loss} on the resulting pair.
Whole components are needed: two singly-labeled stems folding into the same slot must also be summed into one reference.
Unreached slots stay absent; with one label per stem, the construction reduces to the ungrouped case.
Multi-slot stems are rare.
In the training view, $5.9\%$ of stems carry more than one of the \Kfull{} families and $1.06\%$ more than one of the \Kstems{} slots.
Grouping coarsens supervision within a component, which argues for keeping them rare rather than for a different loss.

\section{How the curated subset of MoisesDB was selected.}
\label{app:moises-subset}
We sorted MoisesDB tracks by decreasing number of activated windows and cycled across anchor types, sampling up to ten anchors per type before advancing.
For each selected track, we randomly sampled at least four segments containing the anchor and manually verified or corrected their labels against our taxonomy.
We continued until collecting at least 50 segments per represented stem type.
Selection used no model outputs or separation scores, and the resulting list was frozen before evaluation.

\section{Clarification regarding MoisesDB's segment list}
\label{app:seg_list}
We will be sharing a .json file alongside the code for this work.
The json will include relative paths to the files we've used for evaluation, a list of start time in seconds for the $4$ seconds segments, and an assigned \emph{stem label} for each.

\section{Corpus details}
\label{app:corpus}

\paragraph{Corpus.}
The corpus is an internal set of multitrack songs, disjoint from MoisesDB.
Each song consists of individual stem tracks, and training mixtures are formed by summing them (Sec.~\ref{sec:data}).
The production stage varies across songs, from finished mixes to sketches and incomplete recordings, and mixing quality varies accordingly.

\paragraph{Splits and durations.}
Songs are split by artist, so no artist appears in more than one split (Table~\ref{tab:splits}).
The evaluation split provides the internal held-out set of Sec.~\ref{sec:setup}.
Song-hours count the duration of each song once; the $2{,}764$ activated hours of Fig.~\ref{fig:corpus_stats}a instead sum the activated (non-silent) time of every stem, so a moment at which several stems play is counted once per stem.

\begin{table}[h]
\caption{\textbf{Corpus splits.} Songs are split by artist. Song-hours count each song once; the last column counts only time in which at least two stems are active.}
\label{tab:splits}
\centering
\small
\begin{tabular}{lrrr}
\toprule
Split & Songs & Song-hours & Hours with $\geq 2$ active stems \\
\midrule
Train      & $13{,}741$ & $732.1$ & $649.8$ \\
Validation & $783$      & $41.9$  & $37.3$ \\
Evaluation & $765$      & $41.0$  & $36.4$ \\
\midrule
Total      & $15{,}289$ & $815.0$ & $723.5$ \\
\bottomrule
\end{tabular}
\end{table}

\paragraph{Genres.}
The corpus spans $39$ genres. The most common are electronic (${\sim}17\%$ of songs), pop (${\sim}13.5\%$) and cinematic (${\sim}4.9\%$), followed by a long tail of other genres.

\paragraph{Stem composition and bleed.}
Most stems contain a single instrument family: $5.9\%$ of stems carry more than one of the \Kfull{} families, and $1.06\%$ more than one of the \Kstems{} stem types (App.~\ref{app:objective}).
These rates describe the composition of a stem, not recording bleed.
Since annotators labeled three randomly drawn $5$\,s activated segments of each stem rather than the full track (App.~\ref{app:annotation}), additional instruments or bleed elsewhere in a track were not measured.
``Clean'' is also approximate: as in commercial productions, some stems carry heavy production effects, e.g., long delays on electric guitar.

\section{Training and inference cost}
\label{app:compute}
\modelname{} ($156$M parameters) is trained for $150{,}000$ updates at batch size $256$ on $4$\,s segments (App.~\ref{app:config}), about $5 \times 10^{21}$ FLOPs, or roughly $11$k H100 GPU-hours.
The GPU-hours are measured from the training logs (pure training time, excluding queueing, restarts and in-loop evaluation): the first $23$k updates ran on $64$ GPUs and the remaining $127$k on $128$ GPUs, for about $101$\,h of wall-clock training; the FLOP count is estimated as $3\times$ the measured forward FLOPs.
These figures exclude the $50$k-step adversarial fine-tuning, which adds about $5$k GPU-hours ($40$\,h on $128$ GPUs).
At inference, the fixed \Kstems{}-output model produces all stems in a single pass at $4.6\times$ real time on one H100, measured on $60$\,s of audio split into $4$\,s chunks at $50\%$ overlap with Hann overlap-add, batch size $1$, a bf16 network body with fp32 parameters, without \texttt{torch.compile}; the timing covers the full separation call, including STFT/iSTFT, chunking and host-device transfers, but excludes file I/O and model loading.

\section{Silence and leakage metrics}
\label{app:silence}
\cSDR{} is undefined on silent references, so we complement it with metrics computed on the frames where a target is silent or a prediction is near-silent.
Following \citet{weakly-informed-pes,pes-eps-lyrics}, PES is the mean energy of the prediction over frames where the target is silent (lower is better).
Its counterpart EPS, the target energy over frames with a silent prediction, is undefined here, as no system emits exactly silent frames.
We therefore add two thresholded rates at $-60$ dBFS: the \emph{miss rate}, the fraction of active-target frames whose prediction falls below the threshold, and the \emph{false-activation rate}, the fraction of silent-target frames whose prediction exceeds it.
All quantities are computed on non-overlapping $1$\,s frames ($44{,}100$ samples, hop $44{,}100$; an incomplete final frame is dropped), per channel.
A frame's energy is $10\log_{10}(\sum_n x[n]^2 + \epsilon)$ with $\epsilon = 10^{-12}$, as in the reference implementation of \citet{pes-eps-lyrics}, so an all-zero frame scores $-120$ dB.
PES is reported in these units (dB of frame energy); subtracting $10\log_{10}(44{,}100) \approx 46.4$ dB converts it to the mean frame level in dBFS, which we report as the residual level.
A target frame counts as silent for PES when it is exactly zero, which in practice occurs on stems absent from the evaluated window; for the thresholded rates, a frame is silent when its RMS is below $-60$ dBFS.
PES is averaged over the qualifying frames and channels of each (window, stem) pair, then over all such pairs; the miss and false-activation rates pool all qualifying (channel, frame) counts across windows and stems.
On MoisesDB this covers $304$ windows of $4$\,s, pooled over the $11$ stems.

\begin{table}[h]
\caption{\textbf{Silence and leakage on MoisesDB.} PES and residual level in silent-target frames (lower is better); miss and false-activation rates at $-60$ dBFS (lower is better). The Fusion-only and $+$De-Mix rows are the corresponding configurations of Table~\ref{tab:abl-arch}.
PES alone favours systems that often output silence: Banquet and HTDemucs reach the lowest PES but also the highest miss rates, so PES should be read together with the miss rate.}
\label{tab:silence}
\centering
\small
\begin{tabular}{lcccc}
\toprule
Model & PES (dB) & Residual (dBFS) & Miss (\%) & False act.\ (\%) \\
\midrule
Banquet          & $-34.0$ & $\approx -80$ & $11.1$ & $24.7$ \\
HTDemucs         & $-34.7$ & $\approx -81$ & $21.2$ & $13.3$ \\
SCNet~L          & $-13.9$ & $\approx -60$ & $6.4$  & $45.8$ \\
BS-RoFormer      & $-27.6$ & $\approx -74$ & $7.8$  & $12.5$ \\
\midrule
Fusion only      & $-15.3$ & $\approx -62$ & $7.5$  & $22.6$ \\
$+$ De-Mix       & $-20.6$ & $\approx -67$ & $7.7$  & $14.5$ \\
\modelname{}     & $-21.2$ & $\approx -68$ & $7.3$  & $14.2$ \\
\bottomrule
\end{tabular}
\end{table}

\section{Ablation on MoisesDB}
\label{app:abl-moises}
Table~\ref{tab:abl-moises} evaluates every \modelname{} and SCNet configuration of Table~\ref{tab:abl-arch} on MoisesDB, which none of them saw during design or model selection.
Significance is assessed with a paired bootstrap over windows, songs and artists ($4{,}000$ replicates), with Holm correction across the compared steps.

\begin{table}[h]
\caption{\textbf{Architecture ablation on MoisesDB}, mean \cSDR{} (dB) over $11$ stems; the internal column repeats Table~\ref{tab:abl-arch}. $\Delta$ is the MoisesDB gain over the configuration a row builds on (SCNet~XL is compared with SCNet~L); $p$ values are paired-bootstrap, Holm-corrected, at window / song / artist level.}
\label{tab:abl-moises}
\centering
\small
\resizebox{\linewidth}{!}{%
\begin{tabular}{lcccc}
\toprule
Configuration & Size (M) & Internal & MoisesDB & $\Delta$ / $p$ (window / song / artist) \\
\midrule
SCNet~L (paper loss)            & $53$  & $5.12$ & $3.58$ & \\
\quad $+$ our losses            & $53$  & $5.26$ & $3.74$ & $+0.16$ / $0.02$ / $0.11$ / $0.17$ \\
SCNet~XL (own loss)             & $348$ & $5.20$ & $3.62$ & $+0.04$ / $0.67$ / $1.00$ / $1.00$ \\
\quad $+$ our losses            & $348$ & $5.33$ & $3.56$ & $-0.06$ / $0.27$ / $1.00$ / $1.00$ \\
\quad\quad $+$ Fusion           & $332$ & $5.67$ & $3.85$ & $+0.29$ / $0.003$ / $0.015$ / $0.091$ \\
\quad\quad\quad $+$ De-Mix      & $156$ & $6.63$ & $4.54$ & $+0.69$ / $\leq 0.01$ at all levels \\
\quad\quad\quad\quad $+$ add.\ loss (\modelname{}) & $156$ & $6.59$ & $4.40$ & $-0.14$ / $0.27$ / $1.00$ / $1.00$ \\
\quad\quad\quad\quad\quad $+$ adv.\ FT & $156$ & $6.98$ & $4.61$ & $+0.21$ / $0.003$ / $0.049$ / $0.20$ \\
\bottomrule
\end{tabular}}
\end{table}

\section{Controlled four-stem experiment}
\label{app:musdb-controlled}
As a sanity test, we train \modelname{} ($K=4$) on MUSDB18-HQ alone: the $86$ training songs (the $14$ canonical validation songs held out), $4$\,s segments, time-stretch, tail-silence and per-stem polarity augmentation, and our full objective.
We train with AdamW at a constant learning rate of $3\times10^{-5}$ and batch $64$ for up to $1{,}000$ epochs, with early stopping on validation SI-SDR (patience $25$ epochs), and report \cSDR{} of the best-validation checkpoint on the $50$ test songs; the test songs are never used for model selection.
\modelname{} ($K=4$) reuses the architecture and hyper-parameters of the \Kstems{}-stem model without any tuning for four stems.
For HTDemucs, SCNet~L and BS-RoFormer we report the MUSDB18-HQ scores of their MUSDB18-HQ-only variants as published in the original papers \citep{demucs-ht,scnet,bs-roformer}, which train on MUSDB18-HQ without extra data; no MoisesDB scores are available for these variants.
As a generalization test, we evaluate our checkpoint on MoisesDB without fine-tuning.
Its stems are folded onto the four MUSDB18-HQ targets: vocals, drums and bass keep their own stem, and all remaining MoisesDB stems except percussion are summed into \emph{other}.
MoisesDB \emph{percussion} stems (both non-kit a-tonal percussion and pitched percussion such as mallets and glockenspiel) are excluded from both the references and the input mixture, which we re-sum from the four folded targets: we remove them to avoid a taxonomy mismatch on MoisesDB, whose stems we group naively by their metadata; the bowed contrabass, which MoisesDB files under \emph{bass}, stays in bass, although our folded \Kstems{}-stem model places it in \emph{other} through its \emph{strings} slot.
We use the $32$ songs of MoisesDB's test set with percussion tracks excluded, evaluated as full songs with the same protocol as MUSDB18-HQ; $18$ of them contain percussion stems, and one has no bass, which is therefore scored on $31$ songs.
None of these songs or artists appears in MUSDB18-HQ (train or test), by artist and title.
Results are reported in Table~\ref{tab:musdb-controlled}.

\section{Balanced low-data experiment}
\label{app:balanced}
To test whether stem difficulty follows data volume or spectral distinctness (Sec.~\ref{sec:data}, Sec.~\ref{sec:results:objective}), we train a smaller variant (S, $46.0$M parameters: two encoder and decoder layers, six De-Mix attention layers) on a balanced subset with about $14$ activated hours per stem slot, the most that sitar, our rarest stem, allows for every slot.
The subset is drawn from our full pool of $21{,}182$ aligned tracks, which is larger than the $15{,}289$-song corpus of Sec.~\ref{sec:data} (App.~\ref{app:corpus}): whole stems are sampled at random with a fixed seed until each slot reaches $14$ hours, yielding $4{,}880$ tracks.
In $30\%$ of the examples, the mixture is complemented with random stems from other songs, and examples with a single stem are always complemented.
Since sitar usually comes with its characteristic percussion, we remove the drums and pitched-percussion stems from half of the examples that contain sitar, so that sitar is also heard against other sounds.
We train with batch $64$ and learning rate $1.5\times10^{-4}$ for at most $100$k steps, validate every $1$k steps, and stop after $5$k steps without improvement; the best checkpoint is at step $41$k.
For comparison, we train the same S architecture on the full corpus with batch $128$ and learning rate $3\times10^{-4}$ for a fixed $100$k steps, and evaluate its final checkpoint. The two runs thus also differ in batch size, learning rate and stopping rule, and both differ from the main runs in model size and recipe, so we compare them with each other only, not with Table~\ref{tab:full12}.

Table~\ref{tab:balanced} lists the values shown in Fig.~\ref{fig:balanced}.
Equalizing the data lowers the mean by $1.13$ dB (paired difference, full minus $14$\,h, $95\%$ song-level CI $[0.87, 1.36]$) and the no-VDB mean by $0.81$ dB $[0.49, 1.11]$, with the largest drops on drums ($-3.18$), keys ($-2.72$), bass ($-2.45$) and piano ($-1.68$) dB.
Bass, drums and vocals lead in both runs, and the gap between their mean and the mean of the other nine stems narrows only from $8.28$ to $7.01$ dB, in line with the spectral distinctness of the standard stems (Fig.~\ref{fig:similarity}).
Pitched percussion, sitar and sound effects change by less than $0.7$ dB, within overlapping intervals, although pitched percussion goes from $51.5$ activated hours in our corpus to about $14$.

\begin{table}[h]
\caption{\textbf{Balanced low-data experiment}: \cSDR{} (dB) on the internal held-out set for the S model ($46.0$M) trained with about $14$ activated hours per stem and on the full corpus, with $95\%$ song-level bootstrap intervals for the means.}
\label{tab:balanced}
\centering
\footnotesize \setlength{\tabcolsep}{2.0pt}
\resizebox{\textwidth}{!}{%
\begin{tabular}{l*{14}{c}}
\toprule
Data & All & no-VDB & Bass & Drum & Vocl & Keys & SFX & EGtr & Pian & AGtr & Strg & Wind & PPrc & Sitr \\
\midrule
$14$\,h/stem & $4.81$\ciint{4.30}{5.36} & $3.06$\ciint{2.46}{3.70} & $11.39$ & $10.29$ & $8.52$ & $1.28$ & \best{1.21} & $5.16$ & $2.98$ & $4.87$ & $2.55$ & $4.92$ & \best{1.62} & \best{2.91} \\
Full & \best{5.94}\ciint{5.52}{6.39} & \best{3.87}\ciint{3.43}{4.36} & \best{13.84} & \best{13.47} & \best{9.15} & \best{4.00} & $0.90$ & \best{5.81} & \best{4.66} & \best{6.45} & \best{3.73} & \best{5.65} & $1.31$ & $2.27$ \\
\bottomrule
\end{tabular}%
}
\end{table}